\documentclass[aps,prl,10pt,twocolumn,superscriptaddress,
  amsmath,amssymb,nofootinbib,nobibnotes]{revtex4-2}
\pdfoutput=1

\usepackage{graphicx}
\usepackage{fourier}
\usepackage{xcolor}
\definecolor{rossoferrari}{HTML}{D9073D}
\definecolor{light_blue}{rgb}{0.284602,0.317763,0.963947}
\usepackage{hyperref}
\usepackage{verbatim}
\usepackage{slashed}
\usepackage{physics}
\hypersetup{
  colorlinks=true,
  linkcolor=light_blue,
  citecolor=rossoferrari,
  urlcolor=rossoferrari
}

\graphicspath{{figures/}}

\begin{document}

\title{Fate of the Electroweak Vacuum in Standard Model Warm Inflation}

\author{Kyohei Mukaida}
\email{kyohei.mukaida@kek.jp}
\affiliation{Theory Center, IPNS, KEK,
  1-1 Oho, Tsukuba, Ibaraki 305-0801, Japan}
\affiliation{The Graduate University for Advanced Studies (SOKENDAI),
  1-1 Oho, Tsukuba, Ibaraki 305-0801, Japan}

\author{Tenta Tsuji}
\email{tenta@post.kek.jp}
\affiliation{Theory Center, IPNS, KEK,
  1-1 Oho, Tsukuba, Ibaraki 305-0801, Japan}
\affiliation{The Graduate University for Advanced Studies (SOKENDAI),
  1-1 Oho, Tsukuba, Ibaraki 305-0801, Japan}

\author{Hidenaga Watanabe}
\email{hidenaga@post.kek.jp}
\affiliation{Theory Center, IPNS, KEK,
  1-1 Oho, Tsukuba, Ibaraki 305-0801, Japan}
\affiliation{The Graduate University for Advanced Studies (SOKENDAI),
  1-1 Oho, Tsukuba, Ibaraki 305-0801, Japan}

\date{\today}
\begin{flushright}
KEK-TH-2896
\end{flushright}

\begin{abstract}
\noindent
We show that the very dissipation that sustains Standard Model warm inflation can trigger the decay of the electroweak vacuum.
One might instead expect the thermal bath to protect the vacuum by giving the Higgs a positive thermal mass.
However, dissipation through QCD sphalerons can generate charge asymmetries large enough to induce Bose–Einstein condensation of the Higgs.
As the Higgs condenses, it takes up part of the charge, reducing the chemical potential that drives condensation.
By evaluating the free energy at fixed charge densities, we show that the Higgs can either run away or become trapped in a local minimum.
Tracking the evolution of the Higgs condensate and accounting for thermal tunneling, we exclude part of the parameter space previously allowed by CMB observations.
The Higgs condensate in turn modifies inflaton dissipation, potentially altering inflationary predictions such as the scalar spectral index $n_s$.
\end{abstract}

\maketitle

\noindent\textit{\textbf{Introduction.\,---\,}}
Cosmic inflation offers a compelling explanation of primordial
perturbations~\cite{Starobinsky:1980te,Guth:1980zm,Mukhanov:1981xt,Hawking:1982cz}, while its particle-physics
origin remains unknown.
Any viable realization of inflation must be consistent with the Standard Model (SM).
Of particular concern here is the stability of the electroweak (EW) vacuum.
The measured Higgs and top-quark masses suggest that the SM Higgs quartic
coupling turns negative at high energies~\cite{Degrassi:2012ry}.
The EW vacuum is then metastable, with a zero-temperature
lifetime far exceeding the age of the Universe~\cite{Isidori:2001bm,Buttazzo:2013uya,Chigusa:2017dux,Baratella:2024hju}.
Even such a long lifetime does not guarantee survival during high-scale
inflation: quantum fluctuations of a light Higgs can drive it beyond the
potential barrier.
Vacuum survival thus constrains the inflationary scale and Higgs couplings
to the inflaton and gravity~\cite{Espinosa:2007qp,Herranen:2014cua,Espinosa:2015qea,Herranen:2015ima,Ema:2016kpf,Ema:2017rkk}.

A thermal bath may relax these constraints by giving the Higgs a positive
thermal mass.
For SM parameters near their measured central values, thermal vacuum decay
in a radiation-dominated Universe remains negligible even at
$10^{18}\,\mathrm{GeV}$~\cite{Espinosa:2007qp,DelleRose:2015bpo}.
In fact, a thermal bath need not be confined to the post-inflationary epoch.
In warm inflation~\cite{Berera:1995ie,Kamali:2023lzq}, continuous inflaton dissipation
sustains a thermal bath despite rapid cosmic expansion.
A longstanding challenge in warm inflation is to sustain dissipation
without large thermal corrections to the inflaton potential~\cite{Yokoyama:1998ju}.
This can be achieved through an axion-like coupling to the topological
density of a non-Abelian gauge theory~\cite{McLerran:1990de,Berghaus:2019whh,Laine:2021ego}.
Recently, such a coupling to gluons has been shown to yield observationally
viable warm inflation through QCD sphalerons~\cite{Berghaus:2025dqi}.
One might then expect the SM plasma itself to protect the EW vacuum in
this scenario.

In this realization, however, the very process that sustains the thermal
bath also generates charge asymmetries.
The rolling inflaton biases QCD sphaleron transitions, generating chiral
quark asymmetries~\cite{Drewes:2023khq,Berghaus:2025dqi}.
Yukawa interactions redistribute these asymmetries, inducing a Higgs
chemical potential~\cite{Domcke:2020kcp}.
A sufficiently large chemical potential can overcome the stabilizing
thermal mass and render the symmetric phase unstable to Bose--Einstein
condensation of the Higgs~\cite{Linde:1979pr,Bajc:1997ky,Gynther:2003za,Mojahed:2026brt}.
The instability of the symmetric phase alone cannot determine the fate of
the EW vacuum, since the chemical potentials change as the Higgs condenses.

In this Letter, we show that the induced Higgs chemical potential can
destabilize the symmetric phase in SM warm inflation.
Depending on the parameters, the Higgs can either run away to large field
values or become trapped in a local minimum of the free energy.
Charge redistribution into the condensate makes the latter possible even
for a negative Higgs quartic coupling.
We construct the Higgs free energy at fixed temperature and approximately
conserved charge densities and follow its local minimum self-consistently
with the inflationary background and charge transport.
We assess vacuum decay through the loss of this minimum or thermal
tunneling for different top-quark masses.
We find that the EW vacuum can survive for suitable parameters, while
requiring its survival excludes part of the parameter space previously
found to be consistent with cosmological observations.

\smallskip\noindent\textit{\textbf{Charge production in the symmetric phase.\,---\,}}
We first review charge production in SM warm inflation,
assuming a vanishing Higgs condensate ($h=0$), with the Higgs doublet
background written as $(0,h/\sqrt{2})^{\rm T}$.
The model of Ref.~\cite{Berghaus:2025dqi} is specified by
\begin{equation}
V_\phi=\lambda_\phi\phi^4,\qquad
\mathcal L_{\rm int}=-\frac{\alpha_s}{8\pi}\frac{\phi}{f_a}
G^a_{\mu\nu}\widetilde G^{a\mu\nu},
\end{equation}
where $\phi$ is the inflaton, $f_a$ controls its coupling to gluons,
and $\alpha_s=g_s^2/(4\pi)$ with $g_s$ the strong gauge coupling.
QCD sphalerons dissipate the inflaton's energy, sustaining a thermal bath
during inflation. We take the benchmark values of $\lambda_\phi$, together with the normalization of the scalar curvature power spectrum amplitude $A_s$ from Ref.~\cite{Laine:2025rll}. Since we include the running of the couplings and the Higgs chemical potential $\mu_H$, we refit $f_a$ so as to reproduce the same $A_s$. The details are given in Supplemental Material.

The rolling inflaton biases QCD sphalerons by $\dot\phi/f_a$,
generating chiral quark asymmetries that oppose the bias.
Hubble dilution prevents complete cancellation and sustains
dissipation~\cite{Berghaus:2025dqi}.
Yukawa interactions and weak sphalerons redistribute the asymmetries,
inducing a Higgs chemical potential.
Since not all reactions equilibrate within a Hubble time, charge transport
must be followed together with the inflationary background.

Assuming kinetic equilibrium, let $q_i$ denote the charge density of species
$i$ and $\mu_i$ the chemical potential entering its distribution function. In linear response~\cite{Domcke:2020kcp},
\begin{equation}\label{eq:transport}
\dot q_i+3Hq_i=-\sum_\alpha n_i^\alpha\frac{\Gamma_\alpha}{T}
\left(\sum_j n_j^\alpha\mu_j-\delta_{\alpha,\mathrm{SS}}\frac{\dot\phi}{f_a}\right),
\end{equation}
where $H$ is the Hubble rate, SS denotes strong sphalerons, and $n_i^\alpha$
specifies the signed change in the charge of species $i$ per reaction
$\alpha$. Table~\ref{tab:reactions} lists $\sum_i n_i^\alpha\mu_i$ and the
transport coefficients $\Gamma_\alpha$ for the reactions treated with finite
rates. We retain the massless-fermion charge densities,
$q_i=g_i(\mu_i T^2+\mu_i^3/\pi^2)/6$, and use the leading hard-mode
susceptibility for the Higgs, $q_H=g_H\mu_HT^2/6$.
Here $g_i$ counts internal degrees of freedom with a factor of two for bosons.

The backreaction of the charge densities enters the inflaton equation,
\begin{equation}\label{eq:inflaton}
\ddot\phi+3H\dot\phi+V_\phi'
=-\frac{\Gamma_{\mathrm{SS}}}{Tf_a}
\left(\frac{\dot\phi}{f_a}-\sum_i n_i^{\mathrm{SS}}\mu_i\right).
\end{equation}
Energy conservation gives
\begin{equation}\label{eq:plasma-energy}
\dot\rho_{\rm SM}+3H(\rho_{\rm SM}+p_{\rm SM})
=-\dot\phi(\ddot\phi+3H\dot\phi+V_\phi'),
\end{equation}
with $3M_{\rm Pl}^2H^2=\dot\phi^2/2+V_\phi+\rho_{\rm SM}$, where $M_{\rm Pl}$
is the reduced Planck mass.
In the symmetric phase, we use $p_{\rm SM}=\rho_{\rm SM}/3$ and the
relativistic ideal-gas energy density,
\begin{equation}\label{eq:sm-energy}
\rho_{\rm SM}=\frac{\pi^2g_*}{30}T^4+\frac{T^2}{4}\sum_i g_i\mu_i^2
+\frac{1}{8\pi^2}\sum_{i\ne H}g_i\mu_i^4,
\end{equation}
with $g_*=106.75$.

We take the net strong-sphaleron rate to be linear in the bias
$\Delta\mu_{\rm SS}\equiv\dot\phi/f_a-\sum_i n_i^{\rm SS}\mu_i$,
with the mobility evaluated at zero bias.
As pointed out in Ref.~\cite{Fujita:2025zoa}, this extrapolation is
controlled by the strength of the Chern--Simons force relative to the
magnetic scale $m_{\rm mag}\sim N_c g_s^2T$,
\begin{equation}
\epsilon\equiv\frac{g_s^2|\Delta\mu_{\rm SS}|}{8\pi^2 m_{\rm mag}};
\end{equation}
see also Refs.~\cite{Ghoshal:2026qio,Mojahed:2026brt} for recent discussion.
This ratio exceeds unity at CMB horizon exit in all seven benchmarks,
introducing an uncertainty in the value of $f_a$ inferred from $A_s$.
At the post-inflationary times relevant for EW vacuum decay, however,
the ratio is much smaller than unity, supporting the use of linear response
at those times (see Supplemental Material).

Near the end of inflation, our benchmarks have
$T\sim10^{12}$--$10^{14}\,\mathrm{GeV}$.
We neglect first- and second-generation Yukawa interactions, whose relaxation
rates are assumed to be much smaller than $H$, as well as quark flavor mixing
and lepton-number violation. With vanishing initial asymmetries, the system
reduces to nine charge densities labeled by
$i=(\tau_R,L_{12},L_3,q_{12},t_R,b_R,Q_{12},Q_3,H)$,
with $g_i=(1,4,2,12,3,3,12,6,4)$.
Here $L$ and $Q$ denote left-handed lepton and quark doublets, the subscript
$12$ groups the first two generations, and $q_{12}$ denotes their right-handed
quarks.
Assuming rapid equilibration compared with Hubble expansion, we impose
top Yukawa equilibrium, $\mu_{Q_3}+\mu_H-\mu_t=0$, throughout.
We solve Eq.~\eqref{eq:transport} projected onto the eight independent
charge combinations conserved by this interaction.
Four independent charges are conserved by all retained reactions and
remain zero (see Supplemental Material).

\begin{table}[t]
\caption{Chemical potential combinations and transport coefficients of the
finite-rate SM reactions. WS denotes weak sphalerons, $\alpha_2=g_2^2/(4\pi)$,
and $t$, $b$, and $\tau$ denote right-handed species.
Here $y_b$ and $y_\tau$ are the bottom and tau Yukawa couplings, respectively.}
\label{tab:reactions}
\setlength{\tabcolsep}{3pt}
\begin{ruledtabular}
\begin{tabular}{ccc}
$\alpha$ & $\sum_i n_i^\alpha\mu_i$ & $\Gamma_\alpha/T^4$ \\
\hline
SS & $4\mu_{Q_{12}}-4\mu_{q_{12}}+2\mu_{Q_3}-\mu_t-\mu_b$ & $135\alpha_s^5$ \\
WS & $6\mu_{Q_{12}}+3\mu_{Q_3}+2\mu_{L_{12}}+\mu_{L_3}$ & $12\alpha_2^5$ \\
$Y_b$ & $\mu_{Q_3}-\mu_H-\mu_b$ & $0.008y_b^2$ \\
$Y_\tau$ & $\mu_{L_3}-\mu_H-\mu_\tau$ & $0.0017y_\tau^2$ \\
\end{tabular}
\end{ruledtabular}
\end{table}

\begin{figure}[t]
\centering
  \includegraphics[width=\columnwidth]{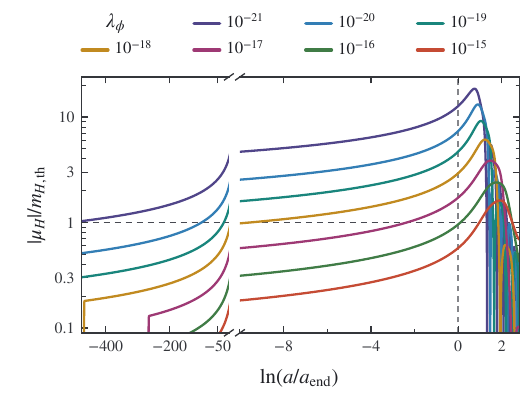}
\caption{Evolution of $|\mu_H|/m_{H,\mathrm{th}}$ for the benchmarks,
assuming $h=0$. The horizontal and vertical dashed lines mark the
instability threshold and the end of inflation ($a=a_{\rm end}$),
respectively.}
\label{fig:symmetric-instability}
\end{figure}

We solve the coupled equations for the benchmarks of Ref.~\cite{Laine:2025rll}
at $h=0$. The curvature of the Higgs potential at the origin is approximately
$m_{H,\mathrm{th}}^2-\mu_H^2$, where
\[
m_{H,\mathrm{th}}^2=T^2\left(
\frac{3g_2^2+g_Y^2}{16}+\frac{y_t^2}{4}+\frac{\lambda_H^{\mathrm{SM}}}{2}
\right)
\]
is the leading-order thermal mass squared at zero density. Here $g_2$ and
$g_Y$ are the electroweak gauge couplings, $y_t$ is the top Yukawa coupling,
and $\lambda_H^{\mathrm{SM}}$ is the SM Higgs quartic coupling.
Figure~\ref{fig:symmetric-instability} shows that $|\mu_H|/m_{H,\mathrm{th}}$
can exceed unity, destabilizing the symmetric phase.
We must therefore account for the Higgs condensate.

\smallskip\noindent\textit{\textbf{Higgs free energy at fixed charges.\,---\,}}
The instability of the symmetric phase need not lead to vacuum decay.
The Higgs condensate can carry part of the charge and reduce the chemical
bias that destabilizes the origin.
To assess whether the Higgs can remain trapped, we consider charge
redistribution on time scales short compared with the evolution of the
temperature and the slow charge densities.
On these time scales, we evaluate the Higgs free energy at fixed temperature
and charges conserved by the top Yukawa interaction, subject to the
constraints of the nine-species description.

Let $q_A$ denote the densities of the seven independent global charges
in this reduced system conserved by the top Yukawa interaction, including
the condensate contribution, and $\bar\mu_A$ their conjugate chemical potentials.
From the grand-potential density $\Omega(h,\{\bar\mu_A\},A_0;T)$ with temporal
electroweak gauge fields $A_0$, we obtain the free-energy density by a
Legendre transform~\cite{Benson:1991nj},
\begin{equation}\label{eq:fixed-charge-free-energy}
\mathcal F=\Omega+\sum_A\bar\mu_Aq_A,\qquad
q_A=-\frac{\partial\Omega}{\partial\bar\mu_A}.
\end{equation}
At fixed $h,T,q_A$, we solve these charge constraints together with
Gauss's law, $\partial\Omega/\partial A_0=0$, enforcing gauge neutrality.
On this solution, $d\mathcal F/dh=\partial\Omega/\partial h$ at fixed $T,q_A$.

We integrate out the fermions and nonzero bosonic Matsubara modes to construct a
three-dimensional effective theory, retaining four-dimensional field normalization.
This description assumes that the chemical potentials and field-dependent
masses are small compared with $\pi T$.
We test the accuracy of this expansion in the Supplemental Material.
For homogeneous Euclidean backgrounds $W_0^3=-ia_3/g_2$ and $B_0=-ia_Y/g_Y$,
the chemical potentials entering the hard-mode integrals are
\[
\mu_j=\bar\mu_j+t_j^3a_3+Y_ja_Y,
\]
where $\bar\mu_j=\sum_A X_A^j\bar\mu_A$ and $X_A^j$, $t_j^3$, and $Y_j$ denote
the global charges, weak isospin, and hypercharge of component $j$.
Gauge bosons have $X_A^j=0$.
We choose $\bar\mu_H=0$, so that $\bar\mu_{Q_3}=\bar\mu_t$.
The symmetric-phase chemical potentials correspond to $a_3=0$.
Through fourth order in the background fields, the hard contribution is
\begin{multline}\label{eq:hard-potential}
\Omega_{\rm hard}=-\frac{\pi^2g_*}{90}T^4
+\frac{m_H^2}{2}h^2+\frac{\lambda_H}{4}h^4\\
-\frac{T^2}{12}\sum_j g_j\mu_j^2
+\frac{1}{24\pi^2}\sum_j(-1)^{F_j}\mu_j^4,
\end{multline}
where $j$ counts Weyl fermions and complex bosonic degrees of freedom once per
particle--antiparticle pair, including two transverse polarizations for charged
gauge bosons. We use $(g_j,F_j)=(1,1)$ for fermions and $(2,0)$ for bosons.
The matched coefficients are
\begin{equation}\label{eq:hard-matching}
\begin{aligned}
m_H^2&=m_{H,\mathrm{th}}^2-\frac{(a_Y-a_3)^2}{4}+\delta m_H^2,\\
\lambda_H&=\lambda_H^{\mathrm{SM}}+\delta\lambda_H.
\end{aligned}
\end{equation}
We match at one loop at the $\overline{\mathrm{MS}}$ scale $\bar\Lambda=T$,
neglecting the zero-temperature Higgs mass parameter and all Yukawa couplings
except $y_t$. The corrections $\delta m_H^2(\{\bar\mu_A\},a_3,a_Y;T)$ and
$\delta\lambda_H(\{\bar\mu_A\};T)$ are given in the Supplemental Material.

The formation of a local Higgs minimum can be understood analytically
from a simplified form of the hard contribution.
Neglecting the matching corrections in Eq.~\eqref{eq:hard-matching}
and the last term in Eq.~\eqref{eq:hard-potential}, we obtain from
Eq.~\eqref{eq:fixed-charge-free-energy}
\begin{multline}\label{eq:hard-fixed-charge}
\mathcal F_{\rm hard}(h)-\mathcal F_{\rm hard}(0)
=\frac{1}{2}m_{H,\mathrm{th}}^2h^2+\frac{1}{4}\lambda_H^{\mathrm{SM}}h^4\\
-\frac{h^2(q_H+\tfrac{2}{3}q_t-\tfrac{1}{3}q_{Q_3})^2}
{2T^2(T^2+\tfrac{25}{22}h^2)}.
\end{multline}
Here $q_H$ includes the condensate contribution, and the charge combination
in the last term is conserved by the top Yukawa interaction and held fixed
as $h$ varies. This term destabilizes the origin for sufficiently large
charge densities, reproducing the instability discussed in the previous
section in the same approximation.
Unlike the negative mass term at fixed chemical potential, it saturates as
the condensate grows, reflecting the redistribution of charge into the
condensate. Depending on the parameters, the positive thermal mass term
can then give rise to a local minimum even for $\lambda_H^{\mathrm{SM}}<0$.

To determine quantitatively whether such a local minimum exists,
we include loop corrections, given the small Higgs quartic coupling.
At fixed background fields and chemical sources $\bar\mu_A$, we integrate out
the Higgs and electroweak gauge zero modes at one loop in Landau gauge.
Including the finite-density Chern--Simons terms for the spatial gauge
fields~\cite{Gynther:2003za,Laine:2005bt}, we obtain
$\Omega=\Omega_{\rm hard}+\Omega_{\rm soft}$, with
\begin{equation}\label{eq:soft-potential}
\Omega_{\rm soft}=\frac{T}{2}\int_{\mathbf p}\Bigg[
\ln\det\left(\mathbf 1+\frac{M^2}{p^2}\right)
+\sum_{s=\pm1}\ln\det{}'\left(\frac{K_s(p)}{p^2}\right)
\Bigg],
\end{equation}
where $\int_{\mathbf p}= \int d^3p/(2\pi)^3$.
Here $M^2$ is the Hessian of $\Omega_{\rm hard}$ with respect to all Higgs
and temporal gauge-field components, and $K_s(p)$ is the inverse propagator
of the spatial gauge fields for helicity $s$, both in canonical normalization.
The prime excludes the photon-like factors, whose possible instability
requires a separate treatment of infrared gauge dynamics.
The matching, kernels, determinant evaluation, and validity of this
approximation are discussed in the Supplemental Material.

Figure~\ref{fig:fixed-charge-minimum} compares the free energy at fixed $T$
and $q_A$, taken from the coupled evolution described below, with the
potential at the same $T$ and fixed $\mu_H$.
As anticipated from the charge redistribution discussed above, a local
minimum appears at fixed charges, whereas the potential at fixed $\mu_H$
has no local minimum.
The comparison with and without the soft contributions shows that they
cannot be neglected in a quantitative analysis of the minimum.

\begin{figure}[t]
\centering
\includegraphics[width=\columnwidth]{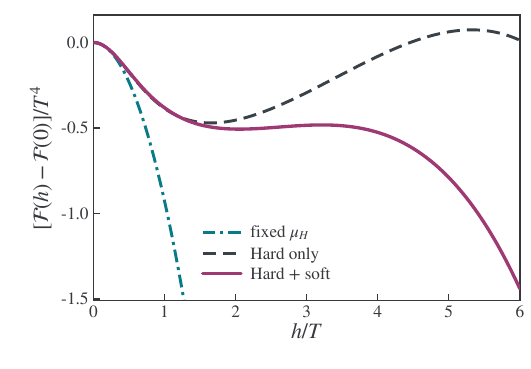}
\caption{Higgs free energy at fixed charges, with and without soft
contributions, and the potential at fixed $\mu_H/T=1.406$.
The temperature and charges are taken at $\ln(a/a_{\rm end})=1.44$
for the $\lambda_\phi=10^{-17}$ benchmark (see Supplemental Material).}
\label{fig:fixed-charge-minimum}
\end{figure}

\smallskip\noindent\textit{\textbf{Evolution with a Higgs condensate.\,---\,}}
To determine whether a local minimum persists throughout the cosmological
evolution, we include the feedback of the condensate on charge transport
and the inflationary background.
We assume that $h$ adiabatically follows the local minimum of $\mathcal F$
as $T$ and $q_A$ evolve, starting from the symmetric phase.
Equation~\eqref{eq:fixed-charge-free-energy} and Gauss's law determine
$\bar\mu_A$ at this minimum.
Since the reactions conserve gauge charges,
$\sum_i n_i^\alpha\mu_i=\sum_A n_A^\alpha\bar\mu_A$, where $n_A^\alpha$
denotes the change in charge $A$ per reaction $\alpha$.
We evolve the charge densities using Eq.~\eqref{eq:transport} with
$(q_i,n_i^\alpha,\mu_i)$ replaced by $(q_A,n_A^\alpha,\bar\mu_A)$.
We use the same background equations, replacing
$\sum_i n_i^{\mathrm{SS}}\mu_i$ with $\sum_A n_A^{\mathrm{SS}}\bar\mu_A$
in Eq.~\eqref{eq:inflaton}.
Neglecting the kinetic energy of the Higgs condensate, we evaluate the
SM equation of state at the local minimum using
\begin{equation}
\label{eq:condensate-eos}
\begin{aligned}
p_{\rm SM}&=-\Omega,\\
\rho_{\rm SM}&=\Omega-T\frac{\partial\Omega}{\partial T}
+\sum_A\bar\mu_Aq_A,
\end{aligned}
\end{equation}
where the temperature derivative is taken at fixed background fields and chemical sources.

The EW vacuum can decay either when the occupied local minimum disappears
or through thermal tunneling. We estimate the thermal nucleation rate per
unit volume as $T^4e^{-S_3/T}$~\cite{Linde:1981zj,DelleRose:2015bpo},
computing the three-dimensional bounce action $S_3$ from $\mathcal F$ at
fixed local charge densities. Allowing the charges to redistribute across
the bubble strengthens the exclusion (see Supplemental Material).
Integrating the nucleation rate over the relevant spacetime volume, we
determine the expected number of nucleated bubbles and regard the vacuum
as unstable if this number exceeds unity.

\begin{figure}[t]
  \centering
  \includegraphics[width=\columnwidth]{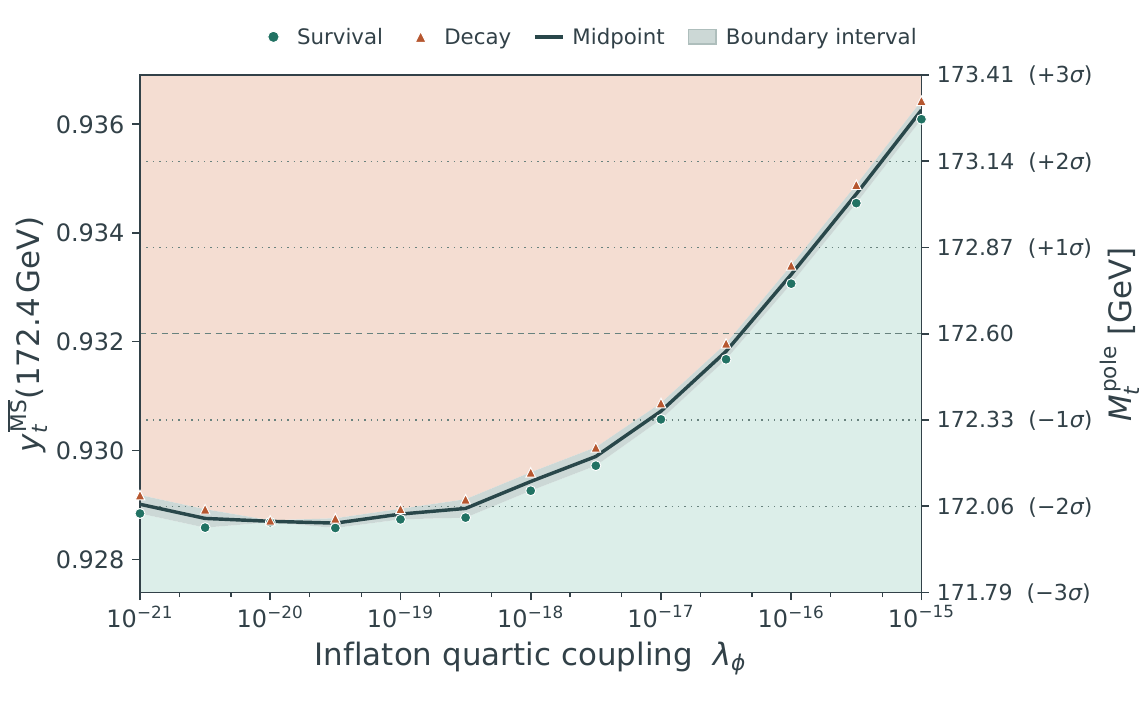}
 \caption{Phase diagram of warm inflation in the Standard Model, showing electroweak vacuum survival and decay as functions of the inflaton quartic coupling $\lambda_\phi$ and the top Yukawa coupling, or equivalently the top pole mass. }
  \label{fig:phase_warm}
\end{figure}

Since EW vacuum stability is sensitive to the top Yukawa coupling,
we vary the top-quark pole mass within $3\sigma$ of
the direct-measurement average, $172.60\pm0.27\,\mathrm{GeV}$~\cite{ParticleDataGroup:2026mpi}.
Figure~\ref{fig:phase_warm} shows the boundary between vacuum survival
and decay in the $(\lambda_\phi,y_t)$ plane.
The region of vacuum survival shrinks as $y_t$ increases.
For the central top-quark mass, the EW vacuum survives only for
$\lambda_\phi=10^{-16}$ and $10^{-15}$ among the seven benchmarks.
EW vacuum survival therefore imposes an additional constraint on
SM warm inflation beyond those from cosmological observations.

\smallskip\noindent\textit{\textbf{Discussion and Conclusions.\,---\,}}
We have shown that the same dissipation that sustains the thermal bath in
SM warm inflation can induce Bose--Einstein condensation of the Higgs.
By carrying part of the charge, the condensate reduces the chemical
potential that drives condensation, allowing a local minimum to form even
for a negative Higgs quartic coupling.
The EW vacuum can survive if this minimum persists until the condensate
disappears and thermal tunneling is sufficiently suppressed.
Requiring vacuum survival excludes part of the parameter space previously
found to be consistent with cosmological observations.

\begin{figure}[t]
  \centering
  \includegraphics[width=\columnwidth]{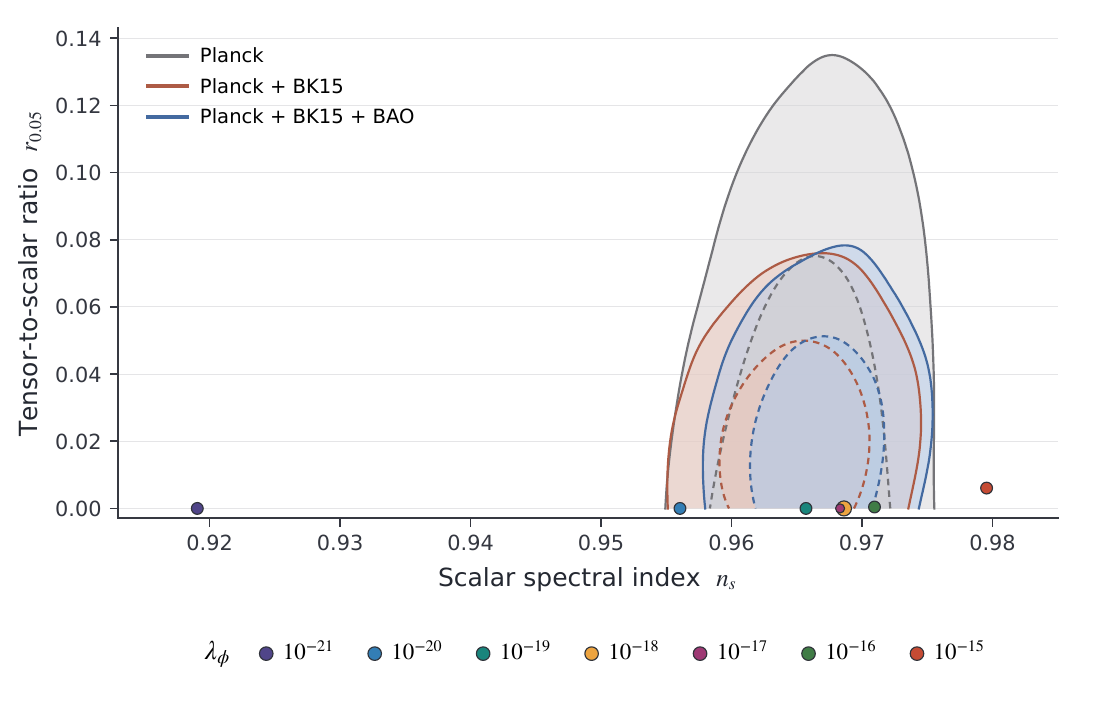}
  \caption{Scalar spectral index \(n_s\) and tensor-to-scalar ratio \(r\) at
\(k_*/a_0=0.05\,\mathrm{Mpc}^{-1}\), evaluated along the vacuum-survival
boundary in Fig.~\ref{fig:phase_warm}. The dashed and solid contours
enclose the 68\% and 95\% credible regions, respectively~\cite{Planck:2018jri}.}
  \label{fig:inflationary_prediction}
\end{figure}

Even in the parameter region where the EW vacuum survives, the CMB
predictions remain uncertain.
At large $\lambda_\phi$, energy transfer through the gauge-field instability
is no longer negligible compared with sphaleron dissipation, according to
the estimate of Ref.~\cite{Fujita:2025zoa}.
Higgs condensation also modifies the inflaton friction through the quark
chemical potentials.
Assuming that the Higgs adiabatically follows the free-energy minimum,
we find that this effect lowers $n_s$ at small $\lambda_\phi$
(Fig.~\ref{fig:inflationary_prediction}).
Reliable CMB predictions require a consistent treatment of both gauge-field
and Higgs dynamics.

The conditions for vacuum survival can in turn change when the model is
extended to account for baryogenesis and solve the strong CP problem.
Interactions responsible for baryogenesis can modify the charge asymmetries
that determine the Higgs chemical potential.
The minimum of the inflaton's quartic potential does not generically coincide
with the field value that cancels the QCD vacuum angle.
A separate QCD axion introduced to solve the strong CP problem can alter the
bias for QCD sphaleron transitions.
Establishing the viability of SM warm inflation therefore requires a joint
analysis of inflationary dynamics, charge transport, and EW vacuum stability.
Although we have focused on SM warm inflation, similar vacuum-stability
constraints may arise in other realizations of warm inflation in which
inflaton dissipation generates charge asymmetries that induce scalar
chemical potentials.

\paragraph{Note added.---}
While this manuscript was being completed, Ref.~\cite{Mojahed:2026brt}
appeared and adopted $|\mu_H|<m_H(T)$ at fixed $\mu_H$.
Our main point, illustrated in Fig.~\ref{fig:fixed-charge-minimum}, is that the stability of the Higgs condensate must be assessed at fixed charge densities: charge redistribution into the condensate can give rise to a local minimum that is absent in the potential at fixed \(\mu_H\).

\paragraph{Acknowledgements.---}
This work was supported by JSPS KAKENHI Grant Nos.\ JP26K07096 (K.M.)
and JP26KJ1238 (T.T.). H.W. was supported by JST SPRING, Japan Grant Number JPMJSP2104. ChatGPT was used for language editing and implementation assistance. The authors checked the derivation, code, references, and all reported results.

\bibliography{references}

\clearpage
\onecolumngrid

\setcounter{section}{0}
\setcounter{subsection}{0}
\setcounter{equation}{0}
\setcounter{figure}{0}
\setcounter{table}{0}

\renewcommand{\theHequation}{supp.\arabic{equation}}
\renewcommand{\theHfigure}{supp.\arabic{figure}}
\renewcommand{\theHtable}{supp.\arabic{table}}

\setcounter{secnumdepth}{2}
\renewcommand{\thesection}{S\arabic{section}}
\renewcommand{\theequation}{S\arabic{equation}}
\renewcommand{\thefigure}{S\arabic{figure}}
\renewcommand{\thetable}{S\arabic{table}}

\begin{center}
\textbf{\large Supplemental Material: Fate of the Electroweak Vacuum in Standard Model Warm Inflation}
\end{center}

\section{Warm inflation benchmarks and charge transport}
\label{sec:supp-transport}

\subsection{Model, charge transport, and homogeneous background}
\label{sec:s1a-model-benchmarks}\label{sec:s1a-transport}

We consider a warm inflation model in which the inflaton $\phi$ has a quartic potential and couples to gluons through the Chern--Simons coupling,
\begin{equation}
 V_\phi=\lambda_\phi\phi^4,\qquad
 \mathcal L_{\rm int}=-\frac{\alpha_s}{8\pi}\frac{\phi}{f_a}
                    G^a_{\mu\nu}\widetilde G^{a\mu\nu}.
\end{equation}

Here $G^a_{\mu\nu}$ is the gluon field strength and $\widetilde G^{a\mu\nu}$
is its dual. A rolling inflaton biases strong sphaleron transitions, generating
a chiral quark asymmetry even when the initial charge densities
vanish~\cite{Berghaus:2025dqi}.

\smallskip\noindent\textit{Charge transport.}
We assume that the Standard Model (SM) particles are in kinetic equilibrium
at a common temperature $T$.
For each reaction $\alpha$, the component $n_i^\alpha$ of its charge vector
is the change in the net particle number of species $i$ in a forward
reaction. At fixed temperature the change of free energy in the plasma is
$\sum_j n_j^\alpha\mu_j$. For strong sphaleron transitions (SS) the
rolling inflaton contributes an additional $-\dot\phi/f_a$ to this
free energy change. To first order in the total change, the
transport equations for the charge densities $q_i$ read~\cite{Domcke:2020kcp}
\begin{equation}
 \dot q_i+3Hq_i
 =-\sum_\alpha n_i^\alpha\frac{\Gamma_\alpha}{T}
    \left(\sum_j n_j^\alpha\mu_j
                 -\delta_{\alpha,\mathrm{SS}}\frac{\dot\phi}{f_a}\right).
 \label{eq:s1a-transport}
\end{equation}

Rapid gauge interactions maintain a common chemical potential within each
gauge multiplet. We impose chemical equilibrium for the top Yukawa interaction at each time, $\mu_{Q_3}+\mu_H-\mu_t=0$. We apply Eq.~\eqref{eq:s1a-transport}
to the charge combinations conserved by this interaction. Their evolution is driven by strong and weak sphaleron transitions (SS and WS) and by the bottom and tau Yukawa interactions, each with its finite rate. We neglect the Yukawa interactions
of the first two generations, quark flavor mixing. Corresponding multiplets of the first two generations then obey the same transport equation per degree of freedom. Since their initial asymmetries vanish, they can be assigned a common chemical potential.
In this basis the species labels $i$ and statistical weights $g_i$ are
\begin{equation}
 i=(\tau_R,L_{12},L_3,q_{12},t_R,b_R,Q_{12},Q_3,H),\qquad
 g_i=(1,4,2,12,3,3,12,6,4).
\end{equation}
Table~\ref{tab:s1a-rates} lists the chemical potential combination for each reaction.

\begin{table}[!htb]
\centering
\renewcommand{\arraystretch}{1.2}
\begin{tabular}{@{}c@{\qquad}l@{\qquad}l@{}}
\hline
 $\alpha$ & $\sum_i n_i^\alpha\mu_i$ & $\Gamma_\alpha/T^4$ \\
\hline
 SS & $4\mu_{Q_{12}}-4\mu_{q_{12}}+2\mu_{Q_3}-\mu_t-\mu_b$
              & $135\alpha_s^5$ \\
 WS & $6\mu_{Q_{12}}+3\mu_{Q_3}+2\mu_{L_{12}}+\mu_{L_3}$
              & $12\alpha_2^5$ \\
 $Y_t$ & $\mu_{Q_3}+\mu_H-\mu_t=0$ & --- \\
 $Y_b$ & $\mu_{Q_3}-\mu_H-\mu_b$ & $0.008y_b^2$ \\
 $Y_\tau$ & $\mu_{L_3}-\mu_H-\mu_\tau$ & $0.0017y_\tau^2$ \\
\hline
\end{tabular}
\caption{Charge vectors for the five reactions and transport
coefficients for SS, WS, $Y_b$, and $Y_\tau$.}
\label{tab:s1a-rates}
\end{table}

Here $\alpha_s=g_s^2/(4\pi)$ and $\alpha_2=g_2^2/(4\pi)$, where $g_s$
and $g_2$ are the strong and weak gauge couplings, and $y_f$ denotes
the Yukawa coupling of fermion $f$. In our convention
$\Gamma_{\rm SS}=\Gamma_{\rm CS}/2$, where $\Gamma_{\rm CS}$ is the
QCD Chern--Simons diffusion rate at zero bias.

\smallskip\noindent\textit{Inflaton and plasma evolution.}
The quark asymmetries generated by strong sphalerons reduce the net
bias for subsequent transitions. Their backreaction on the inflaton
enters through the same combination of chemical potentials as in
Eq.~\eqref{eq:s1a-transport}. The inflaton equation of motion reads
\begin{equation}
 \ddot\phi+3H\dot\phi+V_\phi'
 =-\frac{\Gamma_{\rm SS}}{T f_a}
    \left(\frac{\dot\phi}{f_a}-\sum_i n_i^{\rm SS}\mu_i\right).
 \label{eq:s1a-force}
\end{equation}

Here $V_\phi'=dV_\phi/d\phi$. The rate of energy transfer to the plasma
per unit volume is $-\dot\phi$ times the force on the right-hand side
of Eq.~\eqref{eq:s1a-force}. Energy conservation and the Friedmann
equation give
\begin{align}
 \dot\rho_{\rm SM}+3H(\rho_{\rm SM}+p_{\rm SM})
    &=-\dot\phi\bigl(\ddot\phi+3H\dot\phi+V_\phi'\bigr),
 &3M_{\rm Pl}^2H^2&=\tfrac12\dot\phi^2+V_\phi+\rho_{\rm SM}.
 \label{eq:s1a-cmb-bg}
\end{align}

The plasma temperature and chemical potentials follow from the plasma
energy density and the charge densities through the equation of state.
While the Higgs field stays at the origin, $h=0$, we use the
symmetric-phase equation of state,
\begin{align}
 q_i&=\frac{g_i}{6}\left(\mu_i T^2+\frac{\mu_i^3}{\pi^2}\right)
        \quad(i\ne H),
 &q_H&=\frac{g_H}{6}\mu_H T^2,\nonumber\\
 \rho_{\rm SM}&=\frac{\pi^2g_*}{30}T^4
       +\frac{T^2}{4}\sum_i g_i\mu_i^2
       +\frac{1}{8\pi^2}\sum_{i\ne H}g_i\mu_i^4,
 &p_{\rm SM}&=\rho_{\rm SM}/3,\qquad g_*=106.75 .
 \label{eq:s1a-eos}
\end{align}
Here $g_*$ counts the relativistic degrees of freedom in the energy density.
We use the ideal-gas approximation for massless fermions and the leading
contribution of hard modes to the Higgs charge susceptibility.
Once the origin becomes unstable, we assume that $h$ follows the occupied
minimum of the free energy $\mathcal F$ adiabatically, as in the main text.
We then evolve the charges $q_A$ conserved by the top Yukawa interaction,
replacing $(q_i,n_i^\alpha,\mu_i)$ in Eqs.~\eqref{eq:s1a-transport}
and~\eqref{eq:s1a-force} by $(q_A,n_A^\alpha,\bar\mu_A)$.
At given $\rho_{\rm SM}$ and $q_A$, we determine $T$, $\bar\mu_A$,
$a_3$, $a_Y$, and $h$ from the charge constraints and Gauss's law, together with $\partial\mathcal F/\partial h=0$. In the numerical integration we write the plasma energy equation as an
evolution equation for $\ln T$. At each time step we obtain the chemical
potentials from the charge densities and evaluate the reaction rates and
the force on the inflaton. We run the SM couplings to the renormalization
scale $\bar\Lambda=T$ using the SM beta functions~\cite{Martin:2019lqd}.

\smallskip\noindent\textit{Conserved charges.}
The rolling inflaton generates a chiral quark asymmetry through strong
sphalerons, and weak sphalerons and Yukawa interactions redistribute
this asymmetry among the SM species. The five reaction vectors in
Table~\ref{tab:s1a-rates} are linearly independent, leaving four
independent conserved charges in our nine-component basis.
For each such charge $A$, the net change $\sum_i n_i^A n_i^\alpha$ vanishes in
every reaction $\alpha$. Equation~\eqref{eq:s1a-transport}
then gives $a^3\sum_i n_i^A q_i=\mathrm{const.}$ The corresponding charge densities are
\begin{equation}
 \begin{pmatrix}6Y\\9(\Delta_1+\Delta_2)\\9\Delta_3\\3(B_1+B_2-2B_3)\end{pmatrix}
 =
 \begin{pmatrix}
 -6&-3&-3&1&4&-2&1&1&3\\
 0&-9&0&2&2&2&2&2&0\\
 -9&0&-9&1&1&1&1&1&0\\
 0&0&0&1&-2&-2&1&-2&0
 \end{pmatrix}
 \boldsymbol q .
 \label{eq:s1a-conserved}
\end{equation}
The entries of $\boldsymbol q=(q_i)$ follow the species order given above.
Here $Y=\sum_i y_iq_i$ is the hypercharge density, where
$y_i=(-1,-\tfrac12,-\tfrac12,\tfrac16,\tfrac23,-\tfrac13,\tfrac16,\tfrac16,\tfrac12)$
is the hypercharge per degree of freedom, averaged over the components of
each combined species. $B_a$ and $L_a$ denote the baryon and lepton     number
densities of generation $a=1,2,3$, $B=\sum_aB_a$ is the total baryon number
density, and $\Delta_a=B/3-L_a$. In our basis
$B_1+B_2=(q_{q_{12}}+q_{Q_{12}})/3$, $B_3=(q_{t_R}+q_{b_R}+q_{Q_3})/3$,
$L_1+L_2=q_{L_{12}}$, and $L_3=q_{\tau_R}+q_{L_3}$.
With our initial conditions all four combinations vanish at all times.

\smallskip\noindent\textit{Initial conditions.}
We set the initial inflaton value to $\phi_i=7\sqrt{8\pi}\,M_{\rm Pl}$ and
take all initial charge densities to vanish, so that $\mu_i=0$ at the
initial time and the right-hand side of Eq.~\eqref{eq:s1a-force} reduces
to $-\Upsilon_0(T)\dot\phi$ with $\Upsilon_0(T)=\Gamma_{\rm SS}(T)/(Tf_a^2)$.
We choose the initial velocity $\dot\phi_i$ and temperature $T_i$ such
that the evolution starts in the slow-roll regime with the plasma already
in its quasi-stationary state. That is, at the initial time we drop
$\ddot\phi$ in Eq.~\eqref{eq:s1a-force}, and we drop $\dot\rho_{\rm SM}$
in Eq.~\eqref{eq:s1a-cmb-bg}, which amounts to choosing $T_i$ such that
the energy injected by inflaton dissipation equals the loss of radiation
energy from redshifting. We also approximate the initial Hubble rate by
its slow-roll value, $H_i=[V_\phi(\phi_i)/(3M_{\rm Pl}^2)]^{1/2}$. With
$\rho_{\rm SM}=\pi^2g_*T^4/30$ from Eq.~\eqref{eq:s1a-eos} at $\mu_i=0$,
this gives
\begin{equation}
 (3H_i+\Upsilon_0(T_i))\dot\phi_i=-V'_\phi(\phi_i),\qquad
 4H_i\frac{\pi^2g_*}{30}T_i^4=\Upsilon_0(T_i)\dot\phi_i^2 .
 \label{eq:s1a-bg-initial}
\end{equation}
We subsequently solve the coupled background and transport equations
with $H$ given by Eq.~\eqref{eq:s1a-cmb-bg}. We use $N=\ln a$ as the
time variable. Inflation ends at $N_{\rm end}$ when
$\epsilon_H=-\dot H/H^2$ first reaches unity from below, with
$\dot H=-(\dot\phi^2+\rho_{\rm SM}+p_{\rm SM})/(2M_{\rm Pl}^2)$.
We continue the integration to $N_{\rm end}+5$.

\subsection{Scalar perturbations and the curvature power spectrum}
\label{sec:s1-scalar}

For each $\lambda_\phi$, we fit $f_a$ to the scalar amplitude $A_s$ and determine
the spectral index $n_s$ from the slope of the curvature power spectrum.
We compute this spectrum by solving the coupled linear equations for the inflaton
and plasma perturbations. Fluctuations in the plasma temperature and
quark chemical potentials change the strong sphaleron force
$F_{\rm SS}=-(\Gamma_{\rm SS}/Tf_a)(\dot\phi/f_a-\sum_i n_i^{\rm SS}\mu_i)$
on the right-hand side of Eq.~\eqref{eq:s1a-force}. The same force enters the plasma
energy equation through the term $-\dot\phi F_{\rm SS}$ in
Eq.~\eqref{eq:s1a-cmb-bg}.

We treat the plasma as a single perfect fluid and evolve perturbations
in its energy density, velocity, and four independent charge densities.
Each of the four reactions with a finite rate in Table~\ref{tab:s1a-rates}
contributes a stochastic source. We neglect charge diffusion and
viscous stresses, together with their associated noise.

\noindent\textit{Evolution equations.}
With vanishing anisotropic stress, the line element in longitudinal gauge takes 
\begin{displaymath}
ds^2=-(1+2\Psi)\,dt^2+a^2(1-2\Psi)\,d\mathbf{x}^2,
\end{displaymath}
where $t$ is cosmic time, $\mathbf{x}$ denotes comoving coordinates, and $\Psi$ is the
scalar metric potential. In this metric the perturbation in the proper-time derivative of
$\phi$ is $\delta\pi_\phi=\partial_t\delta\phi-\dot\phi\Psi$.

The gradient of the plasma velocity potential $U$ gives the spatial velocity perturbation,
$\delta u_j=\partial_j U$. In the momentum equation we evolve $P=w_{\rm SM}U$, where
$w_{\rm SM}=\rho_{\rm SM}+p_{\rm SM}$ is the enthalpy density.

Top Yukawa equilibrium imposes $\delta\mu_{Q_3}+\delta\mu_H-\delta\mu_t=0$.
Together with the four conservation laws in Eq.~\eqref{eq:s1a-conserved},
this leaves four independent charge perturbations.
For each $\alpha=\mathrm{WS},\mathrm{SS},Y_b,Y_\tau$, let $c_\alpha$ be
the net number of transitions in a comoving volume since the initial
time, divided by its physical volume at time $t$. For a charge
$q_A=\sum_i n_i^Aq_i$ conserved by the top Yukawa interaction,
$n_A^\alpha=\sum_i n_i^A n_i^\alpha$ is its change per transition.
With vanishing initial charges,
\begin{equation}
 \dot c_\alpha+3Hc_\alpha=\langle O_\alpha\rangle,\qquad
 q_A=\sum_\alpha n_A^\alpha c_\alpha,\qquad
 \delta q_A=\sum_\alpha n_A^\alpha\delta c_\alpha ,
 \label{eq:s1a-extents}
\end{equation}

where $\langle O_\alpha\rangle$ is the mean net rate per unit physical volume.

We linearize the equation of state at the occupied minimum to obtain
$\delta T$, $\delta\mu_i$, and $\delta p_{\rm SM}$ from $\delta\rho_{\rm SM}$
and the four $\delta c_\alpha$. Varying the mean net reaction rate
with respect to the temperature, inflaton velocity, and chemical potentials gives
\begin{equation}
 \delta\langle O_\alpha\rangle=
 \langle O_\alpha\rangle\frac{d\ln(\Gamma_\alpha/T)}{d\ln T}\frac{\delta T}{T}
 +\frac{\Gamma_\alpha}{T}\!
  \left(\delta_{\alpha,{\rm SS}}\frac{\delta\pi_\phi}{f_a}
             -\sum_i n_i^\alpha\delta\bar \mu_i\right).
 \label{eq:s1a-dJ}
\end{equation}
The temperature derivative includes the running of the SM couplings.

The stochastic source $\xi_\alpha$ adds to the perturbation in the mean rate,
giving $\Delta O_\alpha=\delta\langle O_\alpha\rangle+\xi_\alpha$. The
resulting perturbation in the force on the inflaton is
$\Delta F_{\rm SS}=-\Delta O_{\rm SS}/f_a$. For a Fourier mode of comoving
wavenumber $k$ and physical wavenumber $K=k/a$, the coupled equations in
cosmic time are
\begin{align}
 \dot\Psi &=-H\Psi+\frac{\dot\phi\delta\phi-P}{2M_{\rm Pl}^2},\label{eq:s1a-metric}\\
 \partial_t\delta\phi &=\delta\pi_\phi+\dot\phi\Psi,\label{eq:s1a-phieq}\\
 \partial_t\delta\pi_\phi
 &=-3H\delta\pi_\phi-(K^2+V_\phi'')\delta\phi
  +3\dot\phi\dot\Psi+(F_{\rm SS}-V_\phi')\Psi+\Delta F_{\rm SS},
 \label{eq:s1a-kgeq}\\
 \partial_t\delta\rho_{\rm SM}
 &=-3H(\delta\rho_{\rm SM}+\delta p_{\rm SM})
   +3w_{\rm SM}\dot\Psi+K^2P-F_{\rm SS}\delta\pi_\phi
   -\dot\phi(\Delta F_{\rm SS}+F_{\rm SS}\Psi),
 \label{eq:s1a-eneq}\\
 \dot P&=-3HP-\delta p_{\rm SM}-w_{\rm SM}\Psi+F_{\rm SS}\delta\phi,
 \label{eq:s1a-momeq}\\
 \partial_t\delta c_\alpha
 &=-3H\delta c_\alpha+c_\alpha(3\dot\Psi+K^2P/w_{\rm SM})
     +\langle O_\alpha\rangle\,\Psi+\Delta O_\alpha .
 \label{eq:s1a-cheq}
\end{align}
Here primes on $V_\phi$ denote derivatives with respect to $\phi$.
A strong sphaleron transition changes the quark charges and transfers
energy between the inflaton and the plasma. The same source $\xi_{\rm SS}$
therefore enters the inflaton, plasma energy, and charge equations.

\noindent\textit{Noise correlator.}
We model the fluctuations $\xi_\alpha$ in the four net reaction rates
as independent sources of white noise with zero mean. For each Fourier
mode, their correlator is
\begin{equation}
 \langle\xi_\alpha(t)\xi_\beta^*(t')\rangle
 =\delta_{\alpha\beta}\delta(t-t')D_\alpha(k,t).
 \label{eq:s1a-noise-corr}
\end{equation}
Each Fourier amplitude includes a factor $\sqrt{k^3/(2\pi^2)}$, so its
variance gives the power per logarithmic interval in $k$.

At low frequencies, we assume that the equilibrium noise strength
$2\Gamma_\alpha$ also applies at the nonzero reaction biases generated
by the rolling inflaton. Laine et al.~\cite{Laine:2025rll} determined
the energy dependence of the inflaton noise by matching the variance
generated by the noise to the thermal part of the equilibrium inflaton
two-point function. We assume the same dependence on the inflaton mode
energy $\epsilon_k$ for all four sources. For $\epsilon_k>0$, the
noise strength is
\begin{equation}
 D_\alpha(k,t)=\frac{K^3}{2\pi^2}\,2\Gamma_\alpha\,
               \frac{\epsilon_k/T}{e^{\epsilon_k/T}-1}.
 \label{eq:s1a-cmb-noise}
\end{equation}
The thermal factor suppresses the noise exponentially for $\epsilon_k\gg T$
and approaches one for $0<\epsilon_k\ll T$. We also use this classical
value of one when $\epsilon_k^2\leq0$.

We evaluate the inflaton mode energy on the homogeneous background,
\begin{equation}
 \epsilon_k^2=K^2-\bigl(\partial_t+\Upsilon_0+\mathcal F_\phi+2H\bigr)
                    (\mathcal F_\phi+H),
 \qquad
 \mathcal F_\phi=\frac{\ddot\phi}{\dot\phi}-\frac{\dot H}{H},
 \label{eq:s1a-mode-energy}
\end{equation}
where $\Upsilon_0=-(\partial F_{\rm SS}/\partial\dot\phi)_{T,\mu_i}
=\Gamma_{\rm SS}/(Tf_a^2)$ is the inflaton damping coefficient at fixed
temperature and chemical potentials.

\noindent\textit{Initial conditions and the two-point function.}
We specify the initial inflaton fluctuation through the curvature
perturbation on uniform-inflaton hypersurfaces,
$\mathcal R_k=-\Psi-H\delta\phi/\dot\phi$. We use the same initial
time $t_1$, defined by $k_*/(aH)=100$, for the pivot mode $k_*$ and
the two modes $k=10^{\pm0.1}k_*$. At this time we impose Bunch--Davies
vacuum initial conditions~\cite{Laine:2025rll}, which select the
positive-frequency mode inside the horizon,
\begin{equation}
 \mathcal R_k=\frac{HK}{2\pi\dot\phi},\qquad
 \dot{\mathcal R}_k=-iK\mathcal R_k .
 \label{eq:s1a-bd-ic}
\end{equation}

We assume adiabatic initial conditions for the plasma. Its density and
velocity perturbations then share the local time shift $\delta t_\phi$
of the inflaton, and the Einstein constraints fix the initial metric
perturbation $\Psi$. At $t_1$ this gives
\begin{equation}
 \Psi=\frac{\dot\phi^2\dot{\mathcal R}_k}{2M_{\rm Pl}^2HK^2},
 \qquad
 \delta t_\phi=-\frac{\mathcal R_k+\Psi}{H}.
 \label{eq:s1a-psi-ic}
\end{equation}
The initial inflaton and plasma perturbations are then
\begin{align}
 \delta\phi&=\dot\phi\,\delta t_\phi,\nonumber\\
 \delta\pi_\phi&=\ddot\phi\,\delta t_\phi
                 -\frac{\dot\phi}{H}\dot{\mathcal R}_k,\nonumber\\
 \delta\rho_{\rm SM}&=\dot\rho_{\rm SM}\,\delta t_\phi,\nonumber\\
 P&=-w_{\rm SM}\,\delta t_\phi,\nonumber\\
 \delta c_\alpha&=\dot c_\alpha\,\delta t_\phi .
 \label{eq:s1a-pert-ic}
\end{align}
Thus each initial charge perturbation is fixed by the inflaton mode.

The equal-time two-point functions form the covariance matrix
$C_k=\langle X_kX_k^\dagger\rangle$, where $X_k$ collects
$\delta\phi$, $\delta\pi_\phi$, $\delta\rho_{\rm SM}$, $P$, the four
$\delta c_\alpha$, and $\Psi$. Writing
Eqs.~\eqref{eq:s1a-metric}--\eqref{eq:s1a-cheq} as
$\dot X_k=M_kX_k+\sum_\alpha b_\alpha\xi_\alpha$ defines the matrix
$M_k$ and the vector $b_\alpha$ multiplying each source. With the
noise strengths $D_\alpha(k,t)$ specified above, the covariance obeys
\begin{equation}
 \dot C_k=M_kC_k+C_kM_k^\dagger
          +\sum_\alpha D_\alpha(k,t)b_\alpha b_\alpha^\dagger,
 \qquad
 C_k(t_1)=X_{k,1}X_{k,1}^\dagger ,
 \label{eq:s1a-covariance}
\end{equation}
where $X_{k,1}$ is the vector of initial mode amplitudes in
Eqs.~\eqref{eq:s1a-bd-ic}--\eqref{eq:s1a-pert-ic}.

We evaluate the curvature power spectrum for all three modes at the
same time $t_{\rm out}$, defined by $k_*/(aH)=10^{-5}$. At this time
the variance of $\mathcal R_k$ gives
\begin{align}
 \mathcal P_{\mathcal R}(k)
 &=\langle|\mathcal R_k(t_{\rm out})|^2\rangle \nonumber\\
 &=\left[
   (C_k)_{\Psi\Psi}
   +2\frac{H}{\dot\phi}\,\mathrm{Re}\,(C_k)_{\delta\phi\,\Psi}
   +\left(\frac{H}{\dot\phi}\right)^2(C_k)_{\delta\phi\,\delta\phi}
   \right]_{t=t_{\rm out}} .
 \label{eq:s1a-projection}
\end{align}
\subsection{The pivot scale and benchmark parameters}
\label{sec:s1a-pivot}

To fit $f_a$ to the observed scalar amplitude, we first determine the time
$N_*$ at which the pivot mode left the Hubble horizon. Following Ref.~\cite{Laine:2025rll},
we relate the observed wavenumber $k_*/a_0=0.05\,\mathrm{Mpc}^{-1}$ to
the scale factor $a_e$ at the radiation-era reference temperature
$T_e=10^{-12}\sqrt{8\pi}M_{\rm Pl}$. Here $a_0$ is the scale factor today.
Once the thermal history gives $N_e=\ln a_e$, we find $N_*$ from the
horizon-exit condition
\[
 \exp(N_*-N_e)\frac{H(N_*)}{T_e}
 =\frac{k_*}{a_eT_e}=4.10\times10^{-27}.
\]
For the four benchmarks with $\lambda_\phi\geq10^{-18}$ in
Table~\ref{tab:s1a-fa}, we evolve the background and charges to
$N_{\rm end}+5$ and then follow the transfer of the inflaton oscillation
energy to the plasma, averaged over oscillations, until the plasma cools
to $T_e$. Moving the start of this averaged evolution from
$N_{\rm end}+5$ to $N_{\rm end}+4$ changes $N_*$ by at most
$6.7\times10^{-6}$ at fixed $f_a$.

For the three smaller couplings in Table~\ref{tab:s1a-fa}, the occupied
minimum disappears after inflation ends and before $N_{\rm end}+5$.
Beyond this point the Higgs field can no longer follow a minimum
adiabatically, so the thermal history down to $T_e$ is not determined by
our calculation. Solely to locate the pivot on these histories, we
assume that all the energy at $N_{\rm end}$ is converted immediately
into radiation, at the temperature
$T_{\rm inst}=(90M_{\rm Pl}^2H_{\rm end}^2/\pi^2g_*)^{1/4}$ with
$H_{\rm end}=H(N_{\rm end})$, and replace $N_e$ and $T_e$ in the
horizon-exit condition by $N_{\rm end}$ and $T_{\rm inst}$.

\noindent\textit{Scalar amplitude and spectral index.}
For each $\lambda_\phi$ and each top-quark pole mass used to match the
SM couplings, we fit $f_a$ so that the curvature power spectrum at the
pivot reproduces the observed amplitude
$A_s=\mathcal P_{\mathcal R}(k_*)=2.10\times10^{-9}$~\cite{Planck:2018jri}.
At each trial $f_a$ we recompute the background and determine $N_*$ as
described above. With $f_a$ fixed, we obtain $n_s$ from the logarithmic
slope of $\mathcal P_{\mathcal R}$ at $k_*$. Table~\ref{tab:s1a-fa}
compares the results with Ref.~\cite{Laine:2025rll}. For
$\lambda_\phi\geq10^{-18}$ our $f_a$ and $n_s$ are close to theirs,
whereas for the three smallest couplings our $f_a$ and $n_s$ are lower.
These values are obtained by assuming that the Higgs field stays
adiabatically at the occupied minimum throughout inflation. Whether this
description is adequate for the smaller couplings has not been
established, and a careful treatment of the Higgs dynamics is needed. This is beyond the scope of our work, and we leave it for future studies.

\begin{table}[!hb]
\centering
\caption{Warm-inflation benchmarks. The fixed-coupling results are from
the lower panel of Table~1 of Ref.~\cite{Laine:2025rll}.
For each $\lambda_\phi$, we set $M_t^{\rm pole}$ halfway between the
largest sampled top-quark mass for which the electroweak vacuum survives
and the smallest for which it decays in the three-dimensional effective
theory. We match $y_t^{\overline{\mathrm{MS}}}(172.4\,\mathrm{GeV})$
to this pole mass and evolve the Standard Model couplings to $Q=T$.
For all seven benchmarks, we use the thermal history of
Sec.~\ref{sec:s1a-pivot} to locate the pivot $k_*/a_0=0.05\,\mathrm{Mpc}^{-1}$
and fit $f_a$ to $A_s=2.10\times10^{-9}$. We evaluate the last two columns
at the first upward crossing of $-\dot H/H^2=1$.}
\label{tab:s1a-fa}\label{tab:s1a-thermal}
\setlength{\tabcolsep}{4pt}
\renewcommand{\arraystretch}{1.13}
\begin{tabular}{@{}c cc@{}c@{}ccc@{}c@{}cc@{}}
\hline
 & \multicolumn{2}{c}{Laine et al.\ (fixed $\alpha_s$)}
 & \hspace{0.8em} & \multicolumn{3}{c}{This work}
 & \hspace{0.8em} & \multicolumn{2}{c}{End of inflation}\\
\cline{2-3}\cline{5-7}\cline{9-10}
$\lambda_\phi$ & $f_a\,[10^{12}\,\mathrm{GeV}]$ & $n_s$
 & & $M_t^{\rm pole}\,[\mathrm{GeV}]$ & $f_a\,[10^{12}\,\mathrm{GeV}]$ & $n_s$
 & & $T_{\rm end}\,[10^{12}\,\mathrm{GeV}]$ & $(H/T)_{\rm end}$\\
\hline
$10^{-21}$ & 0.153 & 0.968 & & 172.06628 & 0.0756 & 0.9191 & & 1.42 & $6.42\times10^{-6}$\\
$10^{-20}$ & 0.278 & 0.970 & & 172.01300 & 0.2224 & 0.9560 & & 4.05 & $1.38\times10^{-5}$\\
$10^{-19}$ & 0.516 & 0.969 & & 172.03556 & 0.4677 & 0.9657 & & 9.45 & $2.69\times10^{-5}$\\
$10^{-18}$ & 1.025 & 0.968 & & 172.13750 & 0.9722 & 0.9686 & & 22.1 & $5.58\times10^{-5}$\\
$10^{-17}$ & 2.27  & 0.967 & & 172.35755 & 2.1696 & 0.9683 & & 54.2 & $1.33\times10^{-4}$\\
$10^{-16}$ & 4.98  & 0.971 & & 172.78544 & 4.8888 & 0.9710 & & 126  & $3.55\times10^{-4}$\\
$10^{-15}$ & 8.56  & 0.980 & & 173.30006 & 8.5789 & 0.9795 & & 239  & $8.54\times10^{-4}$\\
\hline
\end{tabular}
\end{table}

\section{Dimensional reduction and soft gauge contributions}
\label{sec:supp-dimensional-reduction}

In this appendix, we provide details on the dimensional reduction of the finite temperature 4d theory to a 3d effective theory.

\subsection{4d finite-density theory}
The electroweak theory at finite temperatures is described by the Euclidean action
\begin{align}
 S_E &= \int_0^\beta d\tau\int d^3x\,\mathcal L_E, \nonumber\\
 \mathcal L_E &=
 \frac14 F_{\mu\nu}^aF_{\mu\nu}^a+\frac14 B_{\mu\nu}B_{\mu\nu}
 +\abs{D_\mu H}^2-\nu^2 \abs{H}^2 +\lambda_H^{\mathrm{SM}}\abs{H}^4 \nonumber\\
 &\quad+\sum_f\left(\bar Q_f\slashed D Q_f
 +\bar u_f\slashed D u_f+\bar d_f\slashed D d_f
 +\bar L_f\slashed D L_f+\bar e_f\slashed D e_f\right)
 +y_t(\bar Q_3\tilde Ht_R+\bar t_R\tilde H^\dagger Q_3).
\end{align}
Here $F_{\mu\nu}^a=\partial_\mu A_\nu^a-\partial_\nu A_\mu^a
+g_2\epsilon^{abc}A_\mu^bA_\nu^c$ and
$B_{\mu\nu}=\partial_\mu B_\nu-\partial_\nu B_\mu$ are the field strength
tensors for the SU(2) and U(1) gauge fields, respectively.
The $\mathrm{SU}(2)$ gauge field $A_\mu^a$ is denoted by $W_\mu^a$ in the main text.
$D_\mu=\partial_\mu-i g_2 A_\mu^a T^a-i g_Y B_\mu Y$ is the covariant derivative,
where $T^a$ are the SU(2) generators ($T^a=\sigma^a/2$ for a doublet)
and $Y$ is the hypercharge for the field in question.
$Q_f$ is the left-handed quark doublet, $u_f$ and $d_f$ are the right-handed up- and down-type quarks,
$L_f$ is the left-handed lepton doublet, and $e_f$ is the right-handed charged lepton.
The Higgs doublet is denoted by $H$, and $\tilde H=i\sigma_2 H^*$ is its conjugate.
The Yukawa coupling $y_t$ is included only for the top quark ($t_R=u_3$).

The thermodynamics of the system is described by the partition function
\begin{equation}
 Z=\Tr e^{-\beta(\mathcal H-\sum_A\bar\mu_A Q_A)}.
\end{equation}
Here $\mathcal H$ is the Hamiltonian, $\beta=1/T$, and $Q_A$ are the conserved charges with corresponding chemical potentials $\bar\mu_A$.
The gauge charges are constrained by Gauss's law. The global charges are determined
by identifying which reactions are in chemical equilibrium in the temperature regime of interest.
In the main text, only the top Yukawa interaction is in chemical equilibrium.
In the nine-species description, one of the eight conserved combinations is hypercharge.
We use the seven remaining global charges in a basis in which $\bar\mu_H=0$ and
$\bar\mu_{Q_3}=\bar\mu_t$.

The partition function can be expressed as a path integral over the fields in the theory,
\begin{equation}
 \label{eq:partition_function}
 Z=\int\mathcal D\phi\,e^{-S_E[\phi]+\int d\tau\sum_A\bar\mu_A Q_A[\phi]}
  =\int\mathcal D\phi\,e^{-S'_E[\phi]},
\end{equation}
where $\phi$ denotes all the fields in the theory and $S'_E$ is the Euclidean action with chemical potentials included.
In the new action $S'_E[\phi]$, the chemical potentials for the gauge charges can be
absorbed into the temporal components of the gauge fields. We use the backgrounds of the main text,
\begin{equation}
 \langle A_0^3\rangle_{\rm 4d}=-i\frac{a_3}{g_2},\qquad
 \langle B_0\rangle_{\rm 4d}=-i\frac{a_Y}{g_Y}.
\end{equation}
The chemical potentials for the global charges shift the time derivatives of the fermion fields,
\begin{equation}
 \bar f\gamma_\tau D_\tau f\ \to\ \bar f\gamma_\tau(D_\tau-\bar\mu_f)f,
 \qquad \bar\mu_f=\sum_A X_A^f\bar\mu_A .
\end{equation}
Here $X_A^f$ is the charge of $f$ under the global charge $X_A$.
The effective potential of the Higgs field can be computed by performing the
path integral \eqref{eq:partition_function} on the background of $H$.

\subsection{3d effective field theory}
Although the effective potential can be computed directly in the four-dimensional theory,
naive perturbation theory suffers from infrared divergences associated with bosonic Matsubara zero modes.
A consistent perturbative treatment of the leading infrared-sensitive contributions requires the resummation of thermal self-energies.
Dimensional reduction~\cite{Kajantie:1995dw} provides a systematic framework for incorporating thermal resummation
by encoding the effects of the hard modes in the parameters of a three-dimensional effective theory.
This approach was extended to finite density in Ref.~\cite{Gynther:2003za}.

In weakly coupled thermal field theories, there is a hierarchy of characteristic energy scales.
All fermionic modes and bosonic modes with nonzero Matsubara frequencies have frequencies of order $\pi T$ or larger, which define the hard scale.
The temporal components of the gauge fields acquire Debye masses of order $gT$, corresponding to the soft scale, where $g$ denotes a generic gauge coupling.
The non-Abelian magnetic sector is characterized by the ultrasoft scale of order $g^2T$.
Exploiting this hierarchy of scales, we integrate out the hard modes to obtain a three-dimensional effective theory for the bosonic zero modes.
The resulting effective theory for the electroweak sector is an $\mathrm{SU(2)}\times\mathrm{U(1)}$ gauge theory containing the spatial gauge fields $A_i^a$ and $B_i$, the temporal gauge field components $A_0^a$ and $B_0$, and the Higgs doublet.
The effective Lagrangian relevant to our analysis is given by
\begin{align}
 \mathcal L_{3d}={}& f_3+\tfrac14 F_{ij}^a F_{ij}^a+\tfrac14 B_{ij}B_{ij}
 +\abs{D_iH}^2-m_3^2\abs{H}^2+\lambda_3\abs{H}^4
 +\tfrac12(D_i A_0^a)^2+\tfrac12 m_D^2 A_0^a A_0^a \nonumber\\
 &+\tfrac14\lambda_A A_0^a A_0^a A_0^b A_0^b
 +\tfrac12(\partial_iB_0)^2+\tfrac12 m_D^{\prime\,2}B_0^2
 +\tfrac14\lambda_B B_0^4+\tfrac12\lambda_{AB} A_0^a A_0^a B_0^2 \nonumber\\
 &+h_3 H^\dagger H A_0^a A_0^a+h'_3 H^\dagger H B_0^2
 +\gamma_3 B_0 H^\dagger A_0^a T^a H
 +\kappa_1 B_0+\rho H^\dagger A_0^aT^aH+\rho' H^\dagger H B_0
 +\rho_G B_0 A_0^a A_0^a+\kappa_3 B_0^3 \nonumber\\
 &+\alpha\epsilon_{ijk}\left(A_i^a F^a_{jk}
       -\tfrac13 g_3\epsilon^{abc}A_i^a A_j^b A_k^c\right)
 +\alpha'\epsilon_{ijk}B_i B_{jk}.
 \label{eq:supp-3d-lagrangian}
\end{align}
Compared with the Lagrangian in \cite{Gynther:2003za}, we have additional terms
$\frac{1}{4} \lambda_B B_0^4$, $\kappa_3 B_0^3$, and $\frac{1}{2}\lambda_{AB}A_0^a A_0^a B_0^2$.
The coefficients in the effective theory are determined by matching the static
Green's functions of the 4d theory and the 3d theory. We integrate out the hard modes at one loop in Landau gauge to obtain the matching coefficients for the operators retained in the main text.
For later use, we define
\begin{equation*}
 A(\mu)=\psi\!\left(\tfrac12+\frac{i\mu}{2\pi T}\right)
       +\psi\!\left(\tfrac12-\frac{i\mu}{2\pi T}\right)
       +2\gamma_E+2\ln 4,
\end{equation*}
where $\psi$ is the digamma function.
The zero-density logarithms and couplings are written as
\begin{align*}
 \ell&=\frac{1}{16\pi^2},\qquad
 L_b=2\ln\frac{\bar\Lambda}{4\pi T}+2\gamma_E,\qquad
 L_f=L_b+4\ln2,\qquad G_4=3g_2^4+2g_2^2g_Y^2+g_Y^4 .
\end{align*}
Here $\bar \Lambda$ is the renormalization scale in the $\overline{\text{MS}}$ scheme.
The sum $\sum_f$ counts individual Weyl fermions, including color and weak multiplicities,
and $\sum_r$ runs over the three generations. The subscript $\bar\mu=0$ denotes the
value at vanishing global chemical potentials, including all zero-density terms
through one hard loop. The explicit values are given in Eq.~\eqref{eq:supp-zero-density}.

The coefficient of the unit operator and the coefficient of $H^\dagger H$ are
\begin{align}
 f_3&=f_{3,\bar\mu=0}
       -\sum_f\left(\frac{T\bar\mu_f^2}{12}+\frac{\bar\mu_f^4}{24\pi^2T}\right),\nonumber\\
 -m_3^2&=-m_{3,\bar\mu=0}^2+\frac{3y_t^2}{4\pi^2}\,\bar\mu_t^2 .
\end{align}
The electric screening masses are
\begin{align}
 m_D^2&=m_{D,\bar\mu=0}^2+\frac{g_2^2}{4\pi^2}
              \sum_r\left(3\bar\mu_{Q_r}^2+\bar\mu_{L_r}^2\right),\nonumber\\
 m_D^{\prime\,2}&=m_{D,\bar\mu=0}^{\prime\,2}
              +\frac{g_Y^2}{2\pi^2}\sum_fY_f^2\bar\mu_f^2 .
 \label{eq:supp-screening-matching}
\end{align}
The Higgs quartic coupling, the coupling of the Higgs to $A_0^a A_0^a$,
and the spatial $\mathrm{SU}(2)$ gauge coupling are
\begin{align}
 \lambda_3&=\lambda_{3,\bar\mu=0}
 -\frac{3y_t^2T}{16\pi^2}(y_t^2-2\lambda_H^{\mathrm{SM}})A(\bar\mu_t),\nonumber\\
 h_3&=h_{3,\bar\mu=0}+\frac{g_2^4T}{192\pi^2}
       \sum_r\left[3A(\bar\mu_{Q_r})+A(\bar\mu_{L_r})\right],\nonumber\\
 g_3^2&=g_{3,\bar\mu=0}^2+\frac{g_2^4T}{48\pi^2}
       \sum_r\left[3A(\bar\mu_{Q_r})+A(\bar\mu_{L_r})\right].
 \label{eq:supp-quartic-matching}
\end{align}
For the couplings involving the hypercharge field, we obtain
\begin{subequations}
\begin{align}
 g_3^{\prime\,2}&=g_{3,\bar\mu=0}^{\prime\,2}
       +\frac{g_Y^4T}{24\pi^2}\sum_f Y_f^2 A(\bar\mu_f),\nonumber\\
 h'_3&=h'_{3,\bar\mu=0}+\frac{g_Y^4T}{96\pi^2}\sum_f Y_f^2 A(\bar\mu_f),\nonumber\\
 \gamma_3&=\gamma_{3,\bar\mu=0}
       +\frac{g_2g_YT}{48\pi^2}\sum_f\left[g_2^2(t_f^3)^2+g_Y^2 Y_f^2\right]A(\bar\mu_f).
\end{align}
The following coefficients vanish when all $\bar\mu_f=0$.
\begin{align}
 \kappa_1&=-\frac{i g_Y}{6\sqrt T}\sum_fY_f
                  \left(T^2\bar\mu_f+\frac{\bar\mu_f^3}{\pi^2}\right),
 &\kappa_3&=\frac{i g_Y^3\sqrt T}{6\pi^2}\sum_fY_f^3\bar\mu_f,\nonumber\\
 \rho&=-\frac{3i g_2y_t^2\sqrt T}{4\pi^2}\,\bar\mu_t,
 &\rho'&=\frac{5i g_Yy_t^2\sqrt T}{8\pi^2}\,\bar\mu_t,\nonumber\\
 \rho_G&=\frac{i g_Y g_2^2\sqrt T}{8\pi^2}\sum_r(\bar\mu_{Q_r}-\bar\mu_{L_r}), \nonumber \\
 \alpha&=\frac{g_2^2}{32\pi^2}\sum_r(3\bar\mu_{Q_r}+\bar\mu_{L_r}),&
 \alpha'&=\frac{g_Y^2}{16\pi^2}
 \left(\sum_{f\ {\rm left\!-\!handed}}Y_f^2\bar\mu_f-
       \sum_{f\ {\rm right\!-\!handed}}Y_f^2\bar\mu_f\right).
\end{align}
\end{subequations}

The last two coefficients are those of the Chern--Simons terms~\cite{Gynther:2003za,Laine:2005bt}
in Eq.~\eqref{eq:supp-3d-lagrangian}.
The coefficient $\alpha$ vanishes when electroweak sphaleron processes
are in equilibrium. If all Yukawa interactions are also in chemical
equilibrium, $\alpha'$ vanishes as well. In the temperature range
considered here, only the top Yukawa interaction is in chemical equilibrium.
Therefore, both coefficients can be nonzero.

\smallskip\noindent\textit{Zero-density coefficients.}
In the high-temperature regime considered here, we neglect
the zero-temperature Higgs mass parameter $\nu^2$.
The unit-operator coefficient and the masses at zero density are
\begin{subequations}\label{eq:supp-zero-density}
\begin{align}
 f_{3,\bar\mu=0}&=-\frac{\pi^2g_{*}}{90}T^3,\qquad
 -m_{3,\bar\mu=0}^2=m_{H,\mathrm{th}}^2
 =T^2\left(\frac{3g_2^2+g_Y^2}{16}+\frac{y_t^2}{4}+\frac{\lambda_H^{\mathrm{SM}}}{2}\right),\nonumber\\
 m_{D,\bar\mu=0}^2&=\frac{11}{6}g_2^2T^2,\qquad
 m_{D,\bar\mu=0}^{\prime\,2}=\frac{11}{6}g_Y^2T^2 .
\end{align}
The zero-density values of the couplings in Eq.~\eqref{eq:supp-quartic-matching} are
\begin{align}
 \frac{\lambda_{3,\bar\mu=0}}{T}
 &=\lambda_H^{\mathrm{SM}}+\ell\biggl[
  \frac{G_4}{8}
  +L_b\left(\frac32\lambda_H^{\mathrm{SM}}(3g_2^2+g_Y^2)-12(\lambda_H^{\mathrm{SM}})^2-\frac{3G_4}{16}\right)
  +3y_t^2(y_t^2-2\lambda_H^{\mathrm{SM}})L_f\biggr],\nonumber\\
 h_{3,\bar\mu=0}&=\frac{g_2^2T}{4}\biggl\{1+\ell\biggl[
    g_2^2\left(\frac{43}{6}L_b+\frac{25}{2}-4L_f\right)
    +\frac12g_Y^2+12\lambda_H^{\mathrm{SM}}-6y_t^2\biggr]\biggr\},\nonumber\\
 g_{3,\bar\mu=0}^2&=g_2^2T\left[1+\ell g_2^2\left(\frac{43}{6}L_b+\frac23-4L_f\right)\right].
\end{align}
The corresponding hypercharge couplings are
\begin{align}
 g_{3,\bar\mu=0}^{\prime\,2}
 &=g_Y^2T\left[1-\ell g_Y^2\left(\frac16 L_b+\frac{20}{3}L_f\right)\right],\nonumber\\
 h'_{3,\bar\mu=0}&=\frac{g_Y^2T}{4}\biggl\{1+\ell\biggl[
     \frac32g_2^2+g_Y^2\left(-\frac16 L_b+\frac{41}{6}-\frac{20}{3}L_f\right)
     +12\lambda_H^{\mathrm{SM}}-\frac{34}{3}y_t^2\biggr]\biggr\},\nonumber\\
 \gamma_{3,\bar\mu=0}&=g_2g_YT\biggl\{1+\ell\biggl[
     g_2^2\left(\frac{43}{12}L_b+1-2L_f\right)
     +g_Y^2\left(-\frac1{12}L_b+\frac{11}{3}-\frac{10}{3}L_f\right)
     +4\lambda_H^{\mathrm{SM}}+2y_t^2\biggr]\biggr\}.
\end{align}
The temporal quartic couplings are independent of $\bar\mu_f$ at this order.
\begin{align}
 \lambda_A&=\frac{5g_2^4T}{48\pi^2},&
 \lambda_B&=-\frac{371g_Y^4T}{432\pi^2},&
 \lambda_{AB}&=-\frac{3g_2^2g_Y^2T}{16\pi^2}.
\end{align}
\end{subequations}

For Eq.~(7), the one-loop matching of the canonically normalized 3d backgrounds
to the four-dimensional $h,a_3,a_Y$ gives
\begin{align}
 \langle H\rangle_{\rm 3d}
 &=\frac{1}{\sqrt{2T}}\binom{0}{h}
 \left[1+\tfrac{\ell}{2}\left(3y_t^2(L_f-A(\bar\mu_t))
                 -\tfrac34(3g_2^2+g_Y^2)L_b\right)\right],\nonumber\\
 \langle A_0^3\rangle_{\rm 3d}
 &=-\frac{i a_3}{g_2\sqrt T}\left[1+\tfrac{\ell g_2^2}{2}
     \left(\tfrac23\sum_f(t_f^3)^2\bigl[L_f-A(\bar\mu_f)\bigr]-\tfrac{25}{6}L_b-1\right)\right],\nonumber\\
 \langle B_0\rangle_{\rm 3d}
 &=-\frac{i a_Y}{g_Y\sqrt T}\left[1+\tfrac{\ell g_Y^2}{2}
     \left(\tfrac23\sum_fY_f^2\bigl[L_f-A(\bar\mu_f)\bigr]+\tfrac{L_b+2}{6}-\tfrac{20}{3}\right)\right].
 \label{eq:supp-matched-backgrounds}
\end{align}
Here $\langle A_0^{1,2}\rangle=\langle A_i^a\rangle=\langle B_i\rangle=0$.
On these homogeneous backgrounds, the four-dimensional hard grand-potential density is
$T$ times Eq.~\eqref{eq:supp-3d-lagrangian} evaluated at tree level.
In terms of the three-dimensional expectation values in
Eq.~\eqref{eq:supp-matched-backgrounds}, the result is
\begin{align}
 \frac{\Omega_{\rm hard}}{T}
 ={}& f_3+\kappa_1\langle B_0\rangle
 +\tfrac12m_D^2\langle A_0^3\rangle^2
 +\tfrac12m_D^{\prime\,2}\langle B_0\rangle^2
 +\kappa_3\langle B_0\rangle^3+\rho_G\langle B_0\rangle\langle A_0^3\rangle^2
 \nonumber\\
 &+\tfrac14\lambda_A\langle A_0^3\rangle^4
 +\tfrac12\lambda_{AB}\langle A_0^3\rangle^2\langle B_0\rangle^2
 +\tfrac14\lambda_B\langle B_0\rangle^4
 \nonumber\\
 &+\abs{\langle H\rangle}^2\Bigl[
 -m_3^2-\tfrac12\rho\langle A_0^3\rangle+\rho'\langle B_0\rangle
 +h_3\langle A_0^3\rangle^2+h'_3\langle B_0\rangle^2
 -\tfrac12\gamma_3\langle B_0\rangle\langle A_0^3\rangle\Bigr]
 +\lambda_3\abs{\langle H\rangle}^4 .
 \label{eq:supp-hard-3d}
\end{align}

Substituting the matching coefficients and expanding their products through one loop gives
Eq.~(8) of the main text in the high-temperature approximation specified above. In the $\bar\mu_H=0$, $\bar\mu_{Q_3}=\bar\mu_t$ basis,
\begin{align}
 \Omega_{\rm hard}
 ={}&-\frac{\pi^2g_{*}}{90}T^4
 -\sum_f\left[\frac{T^2}{12}(\mu_f)^2+
                   \frac{(\mu_f)^4}{24\pi^2}\right]
 -\frac{T^2}{12}(a_Y^2+5a_3^2)
 +\frac{a_Y^4+6a_Y^2a_3^2+17a_3^4}{192\pi^2}
 \nonumber\\
 &+\frac{h^2}{2}\Biggl\{m_{H,\mathrm{th}}^2-\frac{(a_Y-a_3)^2}{4}
       +\frac{3y_t^2}{4\pi^2}\biggl[
          \bar\mu_t^2+\bar\mu_t\biggl(\frac{5a_Y}{6}+\frac{a_3}{2}\biggr)
          +\frac{A(\bar\mu_t)}{16}(a_Y-a_3)^2\biggr]
 \nonumber\\
 &\hspace{16mm}+c_Ya_Y^2+c_3a_3^2+c_{Y3}a_Ya_3\Biggr\}
 +\frac{h^4}{4}\Biggl\{\lambda_H^{\mathrm{SM}}+\ell\biggl[
       \frac{G_4}{8}+3y_t^4(L_f-A(\bar\mu_t))
       -L_b\biggl(\frac{3G_4}{16}+12(\lambda_H^{\mathrm{SM}})^2\biggr)\biggr]\Biggr\}.
 \label{eq:supp-hard-matched}
\end{align}
Here $\mu_f=\bar\mu_f+t_f^3 a_3+Y_f a_Y$.
Equation~\eqref{eq:supp-hard-matched} keeps the $h$-independent pressure through fourth order
in $a_3,a_Y$, the coefficient of $h^2$ through second order in these backgrounds,
and the coefficient of $h^4$ at $a_3=a_Y=0$. The function $A(\bar\mu_t)$ retains its full dependence on $\bar\mu_t/T$.
The coefficients multiplying the quadratic gauge backgrounds in the $h^2$ term are
\begin{align}
 c_Y&=-\frac{\ell}{4}\left[
 g_2^2\left(\tfrac32-\tfrac94 L_b\right)
 +g_Y^2\left(\tfrac12-\tfrac34 L_b\right)
 +12\lambda_H^{\mathrm{SM}}+y_t^2\left(3L_f-\tfrac{34}{3}\right)\right],\nonumber\\
 c_3&=-\frac{\ell}{4}\left[
 g_2^2\left(\tfrac{23}{2}+\tfrac34 L_b\right)
 +g_Y^2\left(\tfrac12-\tfrac34 L_b\right)
 +12\lambda_H^{\mathrm{SM}}+y_t^2(3L_f-6)\right],\nonumber\\
 c_{Y3}&=\frac{\ell}{2}\left[
 (g_2^2+g_Y^2)\left(\tfrac12-\tfrac34 L_b\right)
 +4\lambda_H^{\mathrm{SM}}+y_t^2(3L_f+2)\right].
 \label{eq:supp-hard-mixed-coefficients}
\end{align}

\subsection{One-loop contribution from the static fields}
\label{sec:supp-soft-gauge}

To obtain the static contribution to $\Omega$, we expand
Eq.~\eqref{eq:supp-3d-lagrangian} about the homogeneous backgrounds
of Eq.~\eqref{eq:supp-matched-backgrounds} to quadratic order in
the gauge and Higgs fluctuations.
We keep the background values fixed and integrate over all
fluctuations of the three-dimensional theory.
All expectation values below denote canonically normalized
three-dimensional fields.
We use the three-dimensional Landau gauge,
$\partial_i A_i^a=\partial_i B_i=0$.
The background fields need not satisfy the classical field equations:
the linear terms are canceled by the sources defining the
background-field effective potential.

\smallskip\noindent\textit{Temporal fields.}
With $p=|\boldsymbol p|$, each of the two real charged components
$\delta A_0^1,\delta A_0^2$ has the kernel
\begin{equation}
 K_{0,\mathrm{c}}(p)=p^2+m_D^2+2h_3|\langle H\rangle|^2
   +\lambda_A\langle A_0^3\rangle^2+\lambda_{AB}\langle B_0\rangle^2
   +2\rho_G\langle B_0\rangle .
 \label{eq:supp-soft-temporal-charged}
\end{equation}
In the neutral basis $(\delta A_0^3,\delta B_0)$, the kernel is
\begin{equation}
 K_{0,\mathrm{n}}(p)=
 \begin{pmatrix}
 \begin{gathered}
 p^2+m_D^2+2h_3|\langle H\rangle|^2\\[-2pt]
 {}+3\lambda_A\langle A_0^3\rangle^2
 +\lambda_{AB}\langle B_0\rangle^2+2\rho_G\langle B_0\rangle
 \end{gathered}
 &
 \begin{gathered}
 -\tfrac12\gamma_3|\langle H\rangle|^2\\[-2pt]
 {}+2\lambda_{AB}\langle A_0^3\rangle\langle B_0\rangle
 +2\rho_G\langle A_0^3\rangle
 \end{gathered}
 \\[9pt]
 \begin{gathered}
 -\tfrac12\gamma_3|\langle H\rangle|^2\\[-2pt]
 {}+2\lambda_{AB}\langle A_0^3\rangle\langle B_0\rangle
 +2\rho_G\langle A_0^3\rangle
 \end{gathered}
 &
 \begin{gathered}
 p^2+m_D^{\prime\,2}+2h'_3|\langle H\rangle|^2\\[-2pt]
 {}+\lambda_{AB}\langle A_0^3\rangle^2
 +3\lambda_B\langle B_0\rangle^2+6\kappa_3\langle B_0\rangle
 \end{gathered}
 \end{pmatrix}.
 \label{eq:supp-soft-temporal-neutral}
\end{equation}
The Debye masses are those of Eq.~\eqref{eq:supp-screening-matching}.
The terms proportional to $\kappa_1,\rho,\rho'$ in
Eq.~\eqref{eq:supp-hard-3d} are linear in the temporal fields and
therefore give no quadratic term at fixed Higgs background.

\smallskip\noindent\textit{Spatial fields.}
Choosing the $z$ axis along $\boldsymbol p$, we express the transverse
$x$ and $y$ components in the circular polarization basis,
\begin{equation*}
 \delta A_s^a=\frac{\delta A_x^a-i s\,\delta A_y^a}{\sqrt{2}},
 \qquad
 \delta B_s=\frac{\delta B_x-i s\,\delta B_y}{\sqrt{2}},
 \qquad s=\pm1 .
\end{equation*}
In this basis, the term $i\epsilon_{i\ell j}p_\ell$ coming from the Chern--Simons terms has eigenvalue $sp$ for
polarization $s$. At fixed $s$, the charged kernel acts on each of
$\delta A_s^1$ and $\delta A_s^2$, and the neutral kernel acts on
the pair $(\delta A_s^3,\delta B_s)$. The two kernels are
\begin{align}
 K^{(s)}_{\mathrm{c}}(p)
 &=p^2+\tfrac12 g_3^2|\langle H\rangle|^2
      +g_3^2\langle A_0^3\rangle^2+4s\alpha p ,
 \label{eq:supp-soft-spatial-charged}\\
 K^{(s)}_{\mathrm{n}}(p)
 &=\begin{pmatrix}
 p^2+\tfrac12 g_3^2|\langle H\rangle|^2+4s\alpha p
 &-\tfrac12 g_3g'_3|\langle H\rangle|^2\\
 -\tfrac12 g_3g'_3|\langle H\rangle|^2
 &p^2+\tfrac12 g_3^{\prime\,2}|\langle H\rangle|^2+4s\alpha' p
 \end{pmatrix}.
 \label{eq:supp-soft-spatial-neutral}
\end{align}

\noindent\textit{Higgs fluctuations.}
We write the Higgs doublet as
\begin{equation}
 H=\frac{1}{\sqrt{2}}
 \begin{pmatrix}
  \chi_1-i\chi_2\\
  v+\sigma+i\chi_3
 \end{pmatrix},
 \qquad
 v=\sqrt{2}\,|\langle H\rangle| .
 \label{eq:supp-soft-higgs-decomposition}
\end{equation}
Here $\sigma$ is the radial fluctuation and $\chi_1,\chi_2,\chi_3$
are the three Goldstone directions.
The quantity $v$ is the canonically normalized three-dimensional
background and is related to $h$ by
Eq.~\eqref{eq:supp-matched-backgrounds}.
In particular, $v=h/\sqrt{T}$ at leading order.

At fixed temporal backgrounds, the Higgs quadratic kernel in the
basis $(\chi_1,\chi_2,\sigma,\chi_3)$ is
\begin{equation}
 K_H(p)=p^2\mathbf{1}_4+
 \operatorname{diag}
 \left(m_{\chi^\pm}^2,m_{\chi^\pm}^2,
       m_\sigma^2,m_{\chi^0}^2\right),
 \label{eq:supp-soft-higgs-kernel}
\end{equation}
where
\begin{align}
 m_{\chi^\pm}^2={}&
 -m_3^2+\lambda_3v^2
 +h_3\langle A_0^3\rangle^2+h'_3\langle B_0\rangle^2
 +\rho'\langle B_0\rangle
 +\frac12\langle A_0^3\rangle
       \bigl(\gamma_3\langle B_0\rangle+\rho\bigr),
 \nonumber\\
 m_{\chi^0}^2={}&
 -m_3^2+\lambda_3v^2
 +h_3\langle A_0^3\rangle^2+h'_3\langle B_0\rangle^2
 +\rho'\langle B_0\rangle
 -\frac12\langle A_0^3\rangle
       \bigl(\gamma_3\langle B_0\rangle+\rho\bigr),
 \nonumber\\
 m_\sigma^2={}&m_{\chi^0}^2+2\lambda_3v^2 .
 \label{eq:supp-soft-higgs-masses}
\end{align}
These are curvatures at fixed chemical potentials and temporal
backgrounds, before imposing the charge constraints.
The Goldstone directions need not have vanishing curvature at
an arbitrary background.

The Higgs fluctuations also mix with the temporal gauge fields.
In the electric basis
$(\delta A_0^1,\delta A_0^2,\delta A_0^3,\delta B_0)$
and the Higgs basis used in
Eq.~\eqref{eq:supp-soft-higgs-kernel}, the mixed quadratic term is
\begin{equation}
 \mathcal L_{\rm mix}^{(2)}
 =
 \begin{pmatrix}
 \delta A_0^1&\delta A_0^2&\delta A_0^3&\delta B_0
 \end{pmatrix}
 X
 \begin{pmatrix}\chi_1\\\chi_2\\\sigma\\\chi_3\end{pmatrix},
 \qquad
 X=v
 \begin{pmatrix}
 \frac12(\gamma_3\langle B_0\rangle+\rho)&0&0&0\\
 0&\frac12(\gamma_3\langle B_0\rangle+\rho)&0&0\\
 0&0&
 2h_3\langle A_0^3\rangle
 -\frac12(\gamma_3\langle B_0\rangle+\rho)&0\\
 0&0&
 2h'_3\langle B_0\rangle+\rho'
 -\frac12\gamma_3\langle A_0^3\rangle&0
 \end{pmatrix}.
 \label{eq:supp-soft-higgs-mixing}
\end{equation}
Thus $\rho$ and $\rho'$ contribute to the coupled quadratic
operator even though they give no electric--electric quadratic
term at fixed Higgs background.
The tadpole coefficient $\kappa_1$ gives no contribution to
the Hessian.

The spatial kinetic terms also generate derivative mixing between
scalar fluctuations and spatial gauge fields.
For homogeneous backgrounds, these terms are proportional to
$p_i\delta A_i^a$ or $p_i\delta B_i$ and vanish in Landau gauge.
The longitudinal and Faddeev--Popov determinants then contribute
only background-independent factors at this order.
The transverse spatial kernels in
Eqs.~\eqref{eq:supp-soft-spatial-charged}
and \eqref{eq:supp-soft-spatial-neutral} are therefore unchanged.

Combining the electric and Higgs fields, we obtain
\begin{equation}
 \mathcal K(p)=
 \begin{pmatrix}
 K_E(p)&X\\
 X^{\mathsf T}&K_H(p)
 \end{pmatrix}
 =p^2\mathbf{1}_8+M^2,
 \qquad
 K_E(p)=
 \operatorname{diag}
 \bigl(K_{0,\mathrm c}(p),K_{0,\mathrm c}(p),
       K_{0,\mathrm n}(p)\bigr),
 \qquad
 M^2=\mathcal K(0).
 \label{eq:supp-soft-full-kernel}
\end{equation}
The last entry in $K_E$ denotes the $2\times2$ neutral block.
The matrix $M^2$ contains two identical charged $2\times2$ blocks,
one neutral $3\times3$ block, and the unmixed $\chi_3$ mode.
Its eight eigenvalues count the four electric and four Higgs
degrees of freedom.

\smallskip\noindent\textit{Grand potential.}
The Gaussian integral over the coupled electric and Higgs
fluctuations, together with the transverse spatial fields, gives
\begin{align}
 \Omega_{\rm soft}^{(1)}
 =\frac T2\int\frac{d^3p}{(2\pi)^3}
 \Bigl\{
 \ln\det\mathcal K(p)
 +\sum_{s=\pm1}\bigl[
 2\ln K_{\mathrm c}^{(s)}(p)
 +\ln\det' K_{\mathrm n}^{(s)}(p)
 \bigr]
 \Bigr\}.
 \label{eq:supp-soft-gauge-potential}
\end{align}
The factor of two in the charged spatial term counts the two
real $\mathrm{SU}(2)$ components.
The prime on the neutral determinant removes the photon-like factors,
as in Eq.~(11) of the main text.
For $|\langle H\rangle|\neq0$ the magnitude of the off-diagonal entry of
Eq.~\eqref{eq:supp-soft-spatial-neutral} is the geometric mean of the
two diagonal mass terms, so $\det K_{\mathrm n}^{(s)}(p)$ contains an
exact factor of $p$. The product over helicities then factorizes as 
\begin{equation}
 \prod_{s=\pm1}\det K_{\mathrm n}^{(s)}(p)
 =p^2\,(p^2+z_\gamma)\,(p^2+z_Z^{(1)})(p^2+z_Z^{(2)}),
 \label{eq:supp-soft-neutral-factorization}
\end{equation}
where $z_\gamma$ is the real root that vanishes for $\alpha=\alpha'=0$.
For $\alpha_\gamma^2\ll m_Z^2$, with
$m_Z^2=\tfrac12(g_3^2+g_3^{\prime\,2})|\langle H\rangle|^2$ and
$\alpha_\gamma=(g_3^{\prime\,2}\alpha+g_3^2\alpha')/(g_3^2+g_3^{\prime\,2})$,
this root is $z_\gamma\simeq-16\alpha_\gamma^2$.
The factors $p^2$ and $p^2+z_\gamma$ describe the massless photon and
its instability for $|\boldsymbol p|<4|\alpha_\gamma|$, which requires
a separate treatment of the infrared gauge dynamics.
We therefore define
$\prod_s\det'K_{\mathrm n}^{(s)}(p)=(p^2+z_Z^{(1)})(p^2+z_Z^{(2)})$,
where $z_Z^{(1,2)}$ are real or form a complex-conjugate pair.
Including both transverse polarizations, we define the six
spatial roots by
\begin{equation}
 \prod_{j=1}^{6}(p^2+z_j)
 =
 \prod_{s=\pm1}
 \bigl[K_{\mathrm c}^{(s)}(p)\bigr]^2
 \det'K_{\mathrm n}^{(s)}(p).
 \label{eq:supp-soft-spatial-roots}
\end{equation}
Using
$\tfrac12\int d^3p/(2\pi)^3\,\ln(p^2+z)
=-z^{3/2}/(12\pi)$
in dimensional regularization, up to a background-independent
constant, we obtain
\begin{equation}
 \Omega=\Omega_{\rm hard}
 -\frac{T}{12\pi}
 \left\{
 \operatorname{tr}\bigl[(M^2)^{3/2}\bigr]
 +\sum_{j=1}^{6}z_j^{3/2}
 \right\}.
 \label{eq:supp-hard-plus-soft}
\end{equation}
The trace sums over all eight eigenvalues of $M^2$.

Finally, we discuss the approximations underlying the calculation above.
In the standard dimensional reduction treatment of the electroweak transition at vanishing chemical potentials, the temporal gauge fields
acquire Debye masses of order \(gT\) and are integrated out
perturbatively. The resulting three-dimensional EFT retains the spatial
gauge fields and the Higgs field, whose long-wavelength fluctuations
can probe the magnetic scale \(g^2T\), where the non-Abelian gauge
dynamics are nonperturbative.

In our setup, we determine the Higgs background by locating the
relevant minimum of the free energy at fixed charge densities and find
\emph{a posteriori} that \(h\sim T\) on the broken-phase branch of
interest. The transverse \(W\) and \(Z\) modes therefore acquire
Higgs-induced masses of order \(gh\sim gT\), comparable to the Debye
masses and parametrically above the magnetic scale. In our baseline
calculation of the homogeneous effective potential, we integrate out
the transverse gauge modes, the temporal gauge fields, and the Higgs
fluctuations together at one loop, taking into account the mixing
between the Higgs fluctuations and the temporal gauge fields.

The Higgs sector requires a separate check. Even for \(h\sim T\),
a Higgs-like mode can have a screening mass as small as \(g^2T\),
in which case its perturbative treatment may become unreliable.
To assess the sensitivity of the Higgs survival boundary to the
treatment of these light modes, we retain the radial Higgs mode and
the light modes in the Goldstone sector in the EFT used to determine
the critical bubble. We found that,
at \(\lambda_\phi=10^{-15}\),
retaining these modes in the EFT
increased the critical top-quark mass from \(173.273\)
to \(173.316\,\mathrm{GeV}\). This relative shift of only
\(0.025\%\) indicates that the treatment of these modes has
little effect on the location of the EW vacuum survival boundary at this benchmark.

\section{Numerical implementation and validity of approximations}
\label{sec:supp-validity}

In this section, we discuss the validation of the approximations used in the main text and the numerical implementation of the free energy minimization.

\subsection{Four-dimensional free energy at fixed charges}
\label{sec:supp-4d-comparison}
The three-dimensional effective theory used in the main text relies on a
separation of scales: its matching expands the hard contributions in the
chemical potentials and in the field-dependent masses divided by the
temperature, and assumes these ratios are small. During the cosmological
evolution, however, the chemical potentials and the top-quark mass become
comparable to the temperature, so this expansion is not guaranteed to
converge. In this section we therefore compute the free energy at fixed
charges directly in four dimensions, without expanding the one-loop hard
contributions in these ratios, and compare it with the result of the
three-dimensional effective theory.

We write down the four-dimensional grand potential density up to one loop, keeping the full dependence on the background fields \(h,a_3,a_Y\). The four-dimensional grand-potential density is given by
\begin{equation}
 \Omega=-\frac{\pi^2g_{*}}{90}T^4-\frac{h^2}{2}\left[\frac{(a_Y-a_3)^2}{4}\right]
   +\frac{\lambda_H^{\mathrm{SM}}}{4}h^4
   -\sum_{\text{Weyl fermions}j}\left(\frac{T^2\mu_j^2}{12}
                           +\frac{\mu_j^4}{24\pi^2}\right)
   +\Delta\Omega_t+\Omega_{B,n\ne0}^{(1)}+\Omega_{\rm soft}.
 \label{eq:supp-4d-hard}
\end{equation}

We evaluate both hard determinants in the gauge and renormalization scheme
of the main text, keeping their full dependence on \(h,a_3,a_Y\). The top contribution relative to its
value at \(h=0\) is
\begin{equation}
 \Delta\Omega_t=-3T\sum_{n\in\mathbb Z}\sum_{s=\pm1}\int_{\mathbf p}
 \ln\!\left[1+\frac{y_t^2h^2/2}
 {\bigl[(2n+1)\pi T-i(\bar\mu_t+5a_Y/12+a_3/4)\bigr]^2
  +\bigl[p+s(a_3-a_Y)/4\bigr]^2}\right].
 \label{eq:supp-4d-top}
\end{equation}

With \(D(u)=(2\pi nT-iu)^2+p^2\), the nonzero bosonic modes contribute
\begin{equation}
\begin{aligned}
 \Omega_{B,n\ne0}^{(1)}
 &=\frac{T}{2}\sum_{n\ne0}\int_{\mathbf p}\Bigg\{
 (d-1)\ln\!\left[\left(1+\frac{(g_2^2+g_Y^2)h^2}{4D(0)}\right)
       \prod_{\sigma=\pm1}\frac{D(\sigma a_3)+g_2^2h^2/4}{D(0)}\right]
 -2\ln\!\left[1+\frac{(2\pi nT)^2a_3^2}{D(0)^2}\right]\\
 &\quad+\ln\!\prod_{\sigma=\pm1}\Bigg[
 \frac{D(\sigma\mu_{H^+})+\lambda_H^{\mathrm{SM}}h^2}{D(0)}
 \left(\frac{D(\sigma a_3)+g_2^2h^2/4}{D(0)}
       +\frac{a_3^2p^2}{D(0)^2}\right)
 +\frac{g_2^2h^2a_Y^2p^2}{4D(0)^3}\Bigg]\\
 &\quad+\ln\!\Bigg[
 \frac{D(0)+(g_2^2+g_Y^2)h^2/4}{D(0)^3}
 \Bigl\{[D(0)+3\lambda_H^{\mathrm{SM}}h^2-\mu_{H^0}^2]
        [D(0)+\lambda_H^{\mathrm{SM}}h^2-\mu_{H^0}^2]
        +4(2\pi nT)^2\mu_{H^0}^2\Bigr\}\\
 &\hspace{16mm}
 +\frac{(g_2^2+g_Y^2)h^2\mu_{H^0}^2p^2}{D(0)^4}
       [D(0)+\lambda_H^{\mathrm{SM}}h^2-\mu_{H^0}^2]
 \Bigg]\Bigg\}.
\end{aligned}
\label{eq:supp-4d-bosons}
\end{equation}
Here \(d=3-2\epsilon\) is the spatial dimension. The first two logarithms
give the spatially transverse gauge and Faddeev--Popov ghost contributions.
The last two give the coupled Higgs and gauge determinants in the charged
and neutral sectors, respectively.
The static contribution is evaluated as in the three-dimensional
calculation, with the photon-like factors removed and the six
spatial roots of Eq.~\eqref{eq:supp-soft-spatial-roots},
\begin{equation}
 \Omega_{\rm soft}=-\frac{T}{12\pi}
 \left\{\operatorname{tr}\bigl[(M^2)^{3/2}\bigr]
        +\sum_{j=1}^{6}z_j^{3/2}\right\}.
 \label{eq:supp-4d-soft}
\end{equation}

\begin{table}[tbp]
\centering
\caption{Higgs field at the top of the barrier and thermal \(O(3)\) bounce
action at \(M_t^{\rm pole}=172.1\,\mathrm{GeV}\). For each \(\lambda_\phi\)
we find the lowest barrier along the 4D thermal history, measuring its
height from the occupied minimum in units of \(T^4\). At this time
we use the same \(T\) and \(q_A\) in both calculations and solve the
charge constraints separately. In the first three rows,
the occupied 3D minimum has already merged with the barrier.}
\label{tab:supp-4d-barrier-bounce}
\begin{tabular}{@{}cr@{\qquad}rr@{\qquad}rr@{}}
\hline
 & & \multicolumn{2}{c}{3D} & \multicolumn{2}{c}{4D} \\
\cline{3-4}\cline{5-6}
\(\lambda_\phi\) & \(\ln(a/a_{\rm end})\)
 & \(h_{\rm top}/T\) & \(S_3/T\) & \(h_{\rm top}/T\) & \(S_3/T\) \\
\hline
\(10^{-21}\) & \(0.406\) & \multicolumn{2}{c}{No barrier} & \(6.413\) & \(448.4\) \\
\(10^{-20}\) & \(0.869\) & \multicolumn{2}{c}{No barrier} & \(4.981\) & \(37.0\) \\
\(10^{-19}\) & \(1.019\) & \multicolumn{2}{c}{No barrier} & \(4.369\) & \(96.6\) \\
\(10^{-18}\) & \(1.191\) & \(4.002\) & \(247.0\) & \(4.084\) & \(277.4\) \\
\(10^{-17}\) & \(1.397\) & \(3.846\) & \(478.0\) & \(3.849\) & \(458.5\) \\
\(10^{-16}\) & \(1.585\) & \(3.679\) & \(641.8\) & \(3.661\) & \(600.8\) \\
\(10^{-15}\) & \(1.699\) & \(3.555\) & \(734.6\) & \(3.534\) & \(688.2\) \\
\hline
\end{tabular}
\end{table}

\begin{figure}[t]
\centering
  \includegraphics[width=0.8\textwidth]{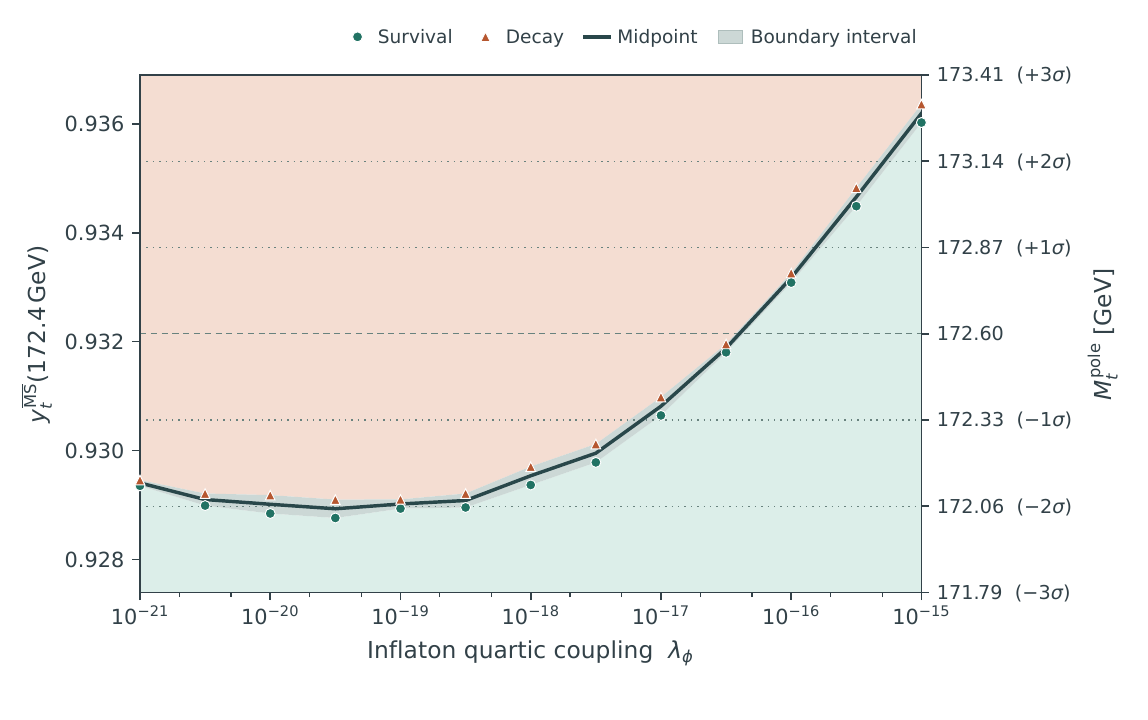}
\caption{Phase diagram of warm inflation in the Standard Model, showing electroweak vacuum survival and decay as functions of the inflaton quartic coupling $\lambda_\phi$ and the top Yukawa coupling (left axis), or
equivalently the top pole mass (right axis). This is the four-dimensional counterpart of Fig.~3 of the main text. During charge transport, the Higgs condensate adiabatically follows the local minimum of the four-dimensional finite-temperature free energy. We use the same free energy to compute the
thermal nucleation rate. At each $\lambda_\phi$, the circle and triangle bracket the boundary from the survival and decay sides, respectively. The solid line connects the midpoints of these intervals.}
\label{fig:4Dphase}
\end{figure}
\begin{figure}[t]
\centering
  \includegraphics[width=0.8\textwidth]{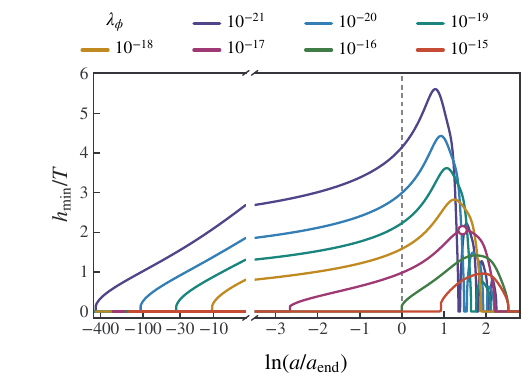}
\caption{Time evolution of the Higgs condensate $h_{\min}/T$ for the
seven benchmark values of $\lambda_\phi$. The condensate grows larger
for smaller $\lambda_\phi$, reaching $h_{\min}/T \sim \mathcal{O}(1)$
for all benchmarks.}
\label{fig:condensate}
\end{figure}

At fixed \(T\) and \(\bar\mu_A\), the coefficient of \(h^2\) in the
four-dimensional hard potential agrees with Eq.~\eqref{eq:supp-hard-matched}
through second order in \(a_3\) and \(a_Y\). The coefficient of \(h^4\)
also agrees at \(a_3=a_Y=0\) for finite \(\bar\mu_t\). In a temporal
gauge background, the mean of the left- and right-handed top chemical
potentials in Eq.~\eqref{eq:supp-4d-top} shifts by \(5a_Y/12+a_3/4\).
To first order in this shift, the top loop gives
\begin{equation}
 \Delta\Omega_t\supset\frac{h^4}{4}\left[-3\ell y_t^4
 \left(\frac{\partial A(\bar\mu_t)}{\partial\bar\mu_t}\right)_{\!T}
 \left(\frac{5a_Y}{12}+\frac{a_3}{4}\right)\right].
 \label{eq:supp-4d-top-insertion}
\end{equation}
This term is fifth order in the background fields and lies beyond the
quartic truncation used in the three-dimensional EFT. At small
\(\lambda_\phi\), it gives a positive correction to the effective Higgs
quartic and thus tends to stabilize the occupied minimum.

To assess the field expansion along the survival boundary, we evaluate
the critical bubble at the peak of nucleation, using the midpoint of
each 3D top-mass bracket. Along these profiles,
\(\lvert\mu_{H^0}\rvert<0.10\,\pi T\). At the top of the barrier,
the ratio \(m_t(h_{\rm top})/(\pi T)\), with
\(m_t(h)=y_t(T)h/\sqrt{2}\), decreases from \(0.68\) at
\(\lambda_\phi=10^{-21}\) to \(0.24\) at \(\lambda_\phi=10^{-15}\).
The Higgs-field expansion at the barrier is therefore better controlled
at larger \(\lambda_\phi\).

Table~\ref{tab:supp-4d-barrier-bounce} compares the two potentials at
\(M_t^{\rm pole}=172.1\,\mathrm{GeV}\), using the same temperature and
charge densities at the time of the lowest barrier on each 4D history.
For the tabulated points with \(\lambda_\phi\geq10^{-18}\), the values
of \(h_{\rm top}/T\) agree to about \(2\%\) or better, and the bounce
actions \(S_3/T\) differ by about \(4\%\)--\(12\%\). At the three
smallest couplings, the 4D potential still has a barrier at charge
densities for which the occupied 3D minimum has already disappeared.

Figure~\ref{fig:4Dphase} shows the survival boundary obtained by
recomputing both the charge transport and the nucleation rate with the
4D free energy. The largest shift in the boundary midpoint occurs at
\(\lambda_\phi=10^{-21}\), where the 4D calculation raises the critical
top pole mass from \(172.066\) to \(172.133\,\mathrm{GeV}\). For
\(\lambda_\phi\geq10^{-18}\), the midpoints differ by less than
\(20\,\mathrm{MeV}\). The three-dimensional EFT thus reproduces the
location of the survival boundary well across the range studied.

\subsection{Charge redistribution during bubble nucleation}
\label{sec:supp-charge-redistribution}
\begin{figure}[t]
\centering
  \includegraphics[width=0.8\textwidth]{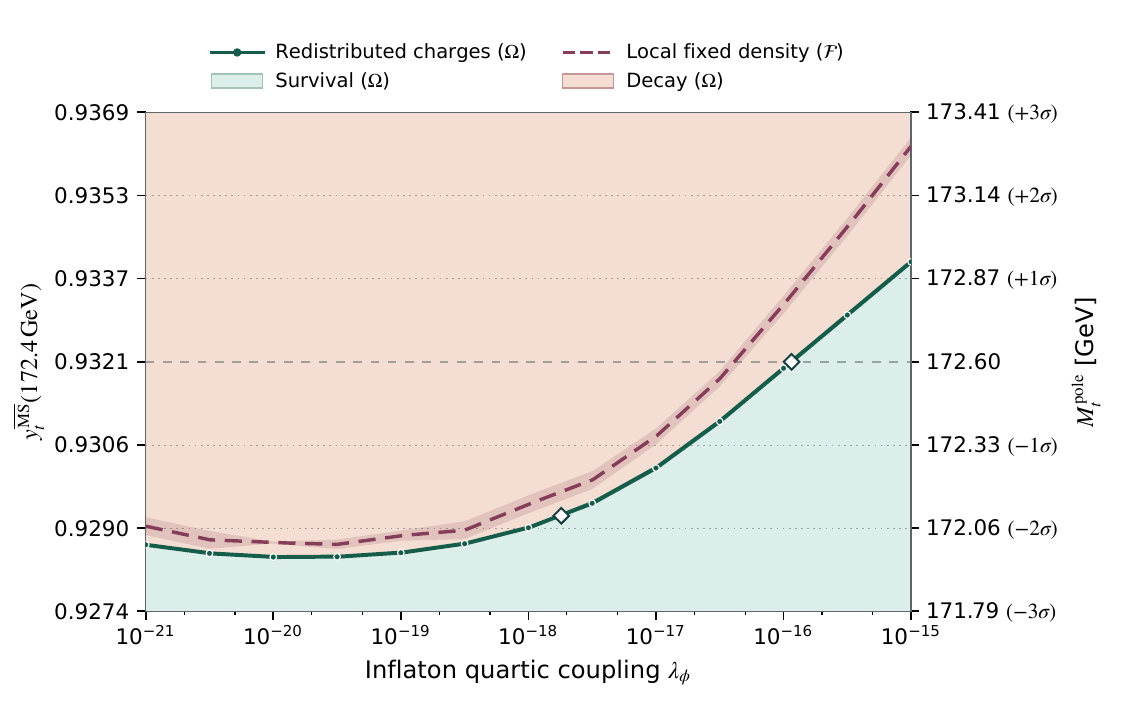}
\caption{Electroweak vacuum survival during warm inflation in the same parameter plane as Fig.~3 of the main text. The solid and dashed curves
show the survival boundaries obtained with the grand potential \(\Omega\)
and the Helmholtz free energy \(\mathcal F\), respectively. The
\(\Omega\) calculation allows the conserved charges to redistribute
across the bubble, while the \(\mathcal F\) calculation fixes their
local densities. The green and peach regions indicate survival and
decay, respectively, in the \(\Omega\) calculation. The narrow bands
show the numerical brackets on each boundary. Open diamonds mark
independent scans in \(\lambda_\phi\) at fixed top-quark pole mass.}
\label{fig:charge-redistribution}
\end{figure}
In the main text, we compute the three-dimensional bounce using the
Helmholtz free-energy density \(\mathcal F\). We hold each conserved
charge density \(q_A\) at its homogeneous background value throughout
the bubble. This prescription describes the limit in which charge
transport across the bubble is negligible. The plasma and the Higgs
condensate can still exchange charge locally. In the opposite limit,
charge transport establishes chemical equilibrium between the bubble
and the surrounding plasma while the background is approximately
stationary. The bounce is then governed by the grand-potential density
\(\Omega\), with the chemical potentials \(\bar\mu_A\) fixed to their
values in the metastable phase far from the bubble. The densities
\(q_A\) can therefore vary across the bubble, with the surrounding
plasma compensating the change so that the total charges are conserved.

Allowing charge to redistribute lowers the free-energy cost of forming
a critical bubble and tightens the upper bound on the top-quark pole
mass, as shown in Fig.~\ref{fig:charge-redistribution}. The largest
shift in our scan occurs at \(\lambda_\phi=10^{-15}\), where the
midpoint of the numerical bracket for the critical mass decreases
from \(173.30\,\mathrm{GeV}\) with \(\mathcal F\) to
\(172.92\,\mathrm{GeV}\) with \(\Omega\), a shift of
\(0.38\,\mathrm{GeV}\). Since the fixed-density limit gives the
weaker exclusion throughout our scan, we adopt it in the main text
as a conservative bound on vacuum survival.

\subsection{Linear response of strong sphalerons}
\label{sec:supp-transport-validity}
Our charge transport equations use the zero-bias strong-sphaleron
mobility, with a net rate linear in the bias
\(\Delta\mu_{\rm SS}\equiv\dot\phi/f_a-\sum_i n_i^{\rm SS}\mu_i\).
A useful diagnostic of this extrapolation is the strength of the
Chern--Simons force on the magnetic scale,
\(g_s^2|\Delta\mu_{\rm SS}|/(8\pi^2m_{\rm mag})\)~\cite{Fujita:2025zoa}~(See recent discussion~\cite{Ghoshal:2026qio,Mojahed:2026brt}).
At horizon exit of the CMB pivot mode, this ratio exceeds unity in all seven benchmarks (Table~\ref{tab:ss-bias-pivot}). Extrapolating the
linear rate to this regime introduces an uncertainty in the value of \(f_a\) inferred from the observed scalar amplitude \(A_s\). At the time of the bounce evaluation, however, the ratio is well below
unity in every benchmark, ranging from \(0.072\) to \(0.151\). This supports the use of linear response at the epoch that determines our vacuum-survival bounds.

\begin{table*}[t]
\centering
\caption{
Strong-sphaleron bias at pivot scale and at the bounce evaluation in each benchmark.
We use \(N=\ln(a/a_{\rm end})\), with \(N=0\) at the end of inflation.
The CMB and bounce evaluation times are denoted by \(N_*\) and
\(N_{\rm b}\), respectively.
Both magnetic-scale ratios use \(m_{\rm mag}=0.54\,g_s^2T\).
}
\label{tab:ss-bias-pivot}
\begin{tabular}{cccccc}
\hline\hline
& \multicolumn{3}{c}{CMB horizon exit}
& \multicolumn{2}{c}{Bounce evaluation}
\\
\cline{2-4}\cline{5-6}
\(\lambda_\phi\)
& \(N_*\)
& \(\dfrac{|\Delta\mu_{\rm SS}|}{T}\)
& \(\dfrac{g_s^2|\Delta\mu_{\rm SS}|}{8\pi^2m_{\rm mag}}\)
& \(N_{\rm b}\)
& \(\dfrac{g_s^2|\Delta\mu_{\rm SS}|}{8\pi^2m_{\rm mag}}\)
\\[6pt]
\hline
\(10^{-21}\) & \(-51.9313\) &   83.13 &  1.950 & 0.7386 & 0.1505  \\
\(10^{-20}\) & \(-53.1456\) &  144.22 &  3.383 & 0.8673 & 0.1449  \\
\(10^{-19}\) & \(-54.1474\) &  235.65 &  5.527 & 1.0179 & 0.1178  \\
\(10^{-18}\) & \(-55.1227\) &  394.81 &  9.260 & 1.2034 & 0.09712 \\
\(10^{-17}\) & \(-56.0892\) &  702.22 & 16.47  & 1.4345 & 0.08647 \\
\(10^{-16}\) & \(-56.9328\) & 1352.00 & 31.71  & 1.6876 & 0.07803 \\
\(10^{-15}\) & \(-57.5463\) & 2404.75 & 56.40  & 1.8873 & 0.07228 \\
\hline\hline
\end{tabular}
\end{table*}

\subsection{Validity of the adiabatic approximation for the Higgs field}
\label{sec:higgs_adiabaticity}

In computing the scalar spectral index \(n_s\), we assume that the homogeneous Higgs field follows the local minimum \(h_{\min}(T,q_A)\) of the free energy as the temperature and charge densities evolve. This assumption requires particular care when the curvature at the origin, \(\left.\partial^2\mathcal{F}/\partial h^2\right|_{h=0}\), changes sign. Once the origin becomes unstable, the local minimum lies at \(h>0\). Determining how long the Higgs field takes to settle near this minimum requires solving its real-time equation of motion in the plasma.

For the three-dimensional benchmark with \(\lambda_\phi=10^{-21}\) in
Table~\ref{tab:s1a-fa}, the origin loses stability about \(467\)
e-folds before the end of inflation, and the CMB pivot mode exits the
horizon about \(52\) e-folds before the end. The interval of about
\(415\) e-folds suggests that the decrease to \(n_s\simeq0.919\) may be
insensitive to the initial motion away from the origin, unless thermal
friction delays relaxation until the pivot perturbations are generated.
A precise prediction for \(n_s\) would still require checking how closely
the Higgs condensate and its perturbations follow the moving minimum.

\subsection{Effect of the chiral plasma instability}
\label{sec:supp-cpi}

The chiral quark asymmetry generated by QCD sphalerons induces a current
along a seed magnetic field. For one helicity, this current amplifies
long-wavelength magnetic fluctuations, giving rise to the chiral plasma
instability (CPI)~\cite{Laine:2005bt}. As the field grows, the chiral
anomaly transfers part of the fermionic asymmetry into magnetic helicity.
In our model, the same quark asymmetry sources the Higgs chemical potential
through the top Yukawa interaction. At fixed temperature and Higgs field,
this charge transfer reduces the magnitude of the effective chemical
potential of the neutral Higgs component. It thus weakens the force toward
large Higgs field values and can enlarge the region in which the
electroweak vacuum survives.

\begin{figure*}[t]
    \centering
    \includegraphics[width=1.\textwidth]{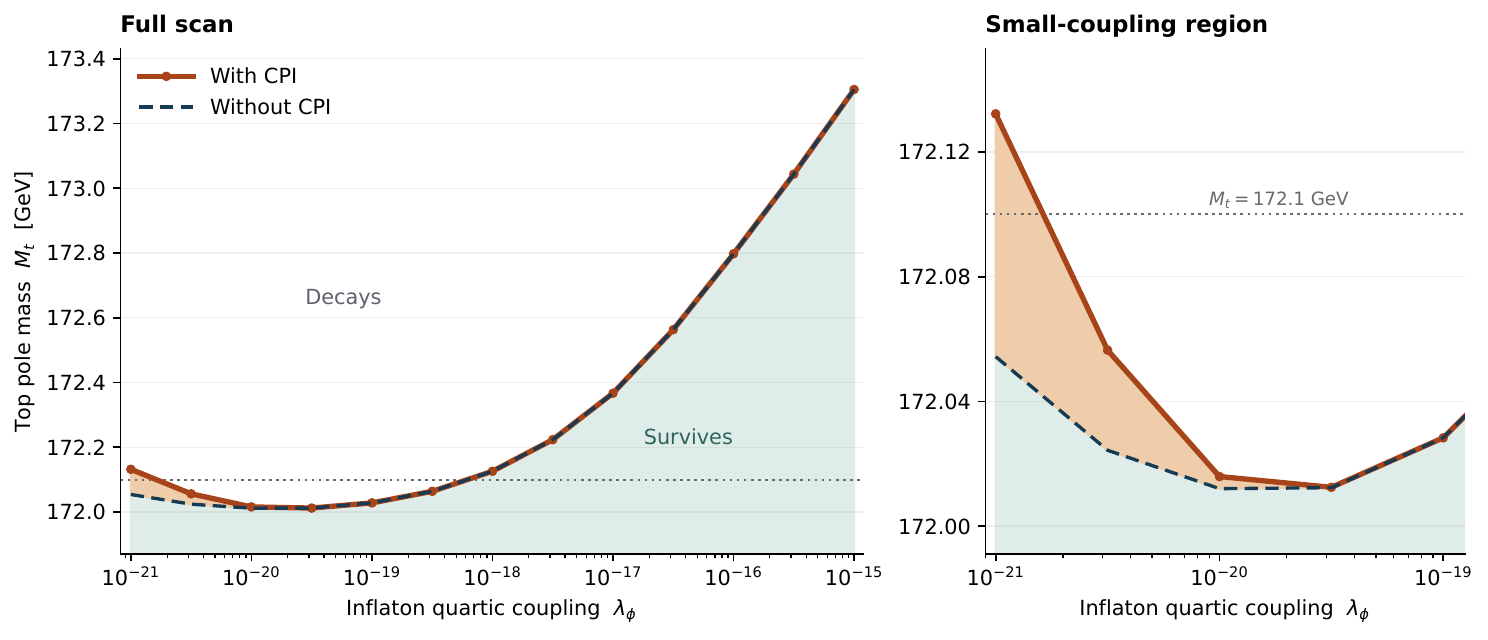}
    \caption{Electroweak-vacuum survival boundary with the CPI
    (solid) and without it (dashed). The vacuum survives below each
    curve. The orange band marks the region that survives once the CPI
    is included. The right panel shows the small-$\lambda_\phi$ region
    on an expanded mass scale.}
    \label{fig:supp-cpi-boundary}
\end{figure*}

Figure~\ref{fig:supp-cpi-boundary} shows the survival boundary in the 3D
theory with and without the CPI. We evolve both magnetic helicities
together with the plasma charges and the inflaton, using a single
relaxation time to model the conductivity at finite wavenumber.
The shift is largest at $\lambda_\phi=10^{-21}$, where the upper bound
on the top pole mass increases from $172.054$ to $172.132\,\mathrm{GeV}$.
The shift falls to $32\,\mathrm{MeV}$ at
$\lambda_\phi=10^{-20.5}$ and to $4\,\mathrm{MeV}$ at
$\lambda_\phi=10^{-20}$. Even the largest shift, $78\,\mathrm{MeV}$,
is small compared with the $0.81\,\mathrm{GeV}$ uncertainty we adopt for
the top pole mass. We therefore neglect the CPI in the main-text phase
diagram at this precision.

\subsection{Chemical equilibrium of the top Yukawa interaction}
\label{sec:supp-top-equilibrium}

In the main text, we assume that the top Yukawa interaction maintains
chemical equilibrium, \(\mu_{Q_3}+\mu_H-\mu_t=0\). We use this condition
both in the charge transport equations and in evaluating the Higgs free
energy at fixed charges. Here we test how accurately this assumption
describes the homogeneous plasma at the times relevant for thermal vacuum
decay.

We first compare the top Yukawa relaxation rate with the Hubble rate
and the strong-sphaleron relaxation rate. For the six benchmarks with
thermal decay at \(M_t^{\rm pole}=172.9\,\mathrm{GeV}\), we evaluate
these rates at the decay times listed in
Table~\ref{tab:reaction-rates-top-172p9}.
The top Yukawa relaxation rate ranges from \(88.2H\) to \(148H\),
whereas the strong-sphaleron relaxation rate ranges from \(0.411H\)
to \(0.890H\). At each benchmark, the top Yukawa interaction thus
restores chemical equilibrium well within a Hubble time and about
200 times faster than strong sphalerons relax the quark chiral asymmetry.

We next determine how much a finite top Yukawa rate changes the chemical
potential of the neutral Higgs component. For each of the seven
three-dimensional benchmarks at \(M_t^{\rm pole}=172.1\,\mathrm{GeV}\),
we solve the charge transport equations twice, using the same histories
of \(T\), \(H\), \(h\), and \(\dot\phi\) and the same leading-order
charge susceptibilities. In the first calculation we impose top Yukawa
equilibrium. In the second we evolve all five reactions with finite rates,
taking \(\Gamma_{Y_t}=0.008\,y_t^2(T)T^4\). At the times used to assess
thermal decay, the finite rate lowers the neutral Higgs chemical potential by \(0.2\%\) to \(1.2\%\) and changes the net strong-sphaleron rate by less than \(0.18\%\). The assumption of top Yukawa equilibrium is well justified in our analysis of electroweak vacuum decay.

\subsection{Light-flavor Yukawa reactions}
\label{sec:supp-light-yukawa}
We omit the Yukawa interactions of the first two generations in
Eq.~\eqref{eq:s1a-transport}. We checked that the Yukawa interactions of the first two generations can
be neglected in our analysis of electroweak vacuum decay. Among these
interactions, the charm Yukawa interaction gives the largest chemical
relaxation rate, \(\gamma_c\). Even at \(\lambda_\phi=10^{-21}\), where
\(\gamma_c/H\) is largest, this ratio stays below \(3\times10^{-3}\)
throughout inflation and up to the epoch that dominates thermal bubble
nucleation. At all seven benchmarks, the integrated rate from pivot exit
to this epoch satisfies \(\int\gamma_c\,dt<0.05\).

\begin{table*}[t]
\centering
\caption{Single-reaction equilibration rates in units of $H$ for
$M_t^{\rm pole}=172.9\,\mathrm{GeV}$, with a finite top Yukawa rate
$\gamma_t=0.048\,y_t^2(T)\,T$. We define $\gamma_\alpha = 6 \Gamma_\alpha /T^3$
for reaction $\alpha$.
The numerical factors multiplying $\gamma_\alpha/H$ in the column headings
are $\sum_i(n_i^\alpha)^2/g_i$. Each thermal bounce is evaluated at fixed temperature and charge densities,
including the charge that changes through the top Yukawa interaction.
The rates are evaluated when the expected bubble count first reaches unity
in the comoving sphere of physical radius $H_*^{-1}$ at $N_*=-55$,
or at $N=5$ if the count stays below unity.
Here $N=\ln(a/a_{\rm end})$.
For the first three rows, $a_{\rm end}$ is determined by continuing the
reference background with Higgs feedback switched off after the
false-vacuum trajectory ends.}
\label{tab:finite-top-rates-172p9}
\setlength{\tabcolsep}{5pt}
\begin{tabular}{c r r r r r r}
\hline
$\lambda_\phi$ & $N$ & $3\gamma_t/(4H)$ & $4\gamma_{\rm SS}/H$ &
$6\gamma_{\rm WS}/H$ & $3\gamma_b/(4H)$ & $7\gamma_\tau/(4H)$ \\
\hline
$10^{-21}$ & $-14.77$ & $148$               &  0.890 & 0.0604 & 0.0285 & 0.0317 \\
$10^{-20}$ &  $-6.67$ & $129$               &  0.733 & 0.0522 & 0.0248 & 0.0281 \\
$10^{-19}$ &  $-2.56$ & $117$               &  0.624 & 0.0465 & 0.0224 & 0.0257 \\
$10^{-18}$ &  $-0.54$ & $106$               &  0.534 & 0.0416 & 0.0202 & 0.0236 \\
$10^{-17}$ &   $0.58$ & $92.4$              &  0.443 & 0.0359 & 0.0176 & 0.0208 \\
$10^{-16}$ &   $1.40$ & $88.2$              &  0.411 & 0.0341 & 0.0168 & 0.0200 \\
$(10^{-15})$ &   $(5.00)$ & $(1.85\times 10^{3})$ & (12.0)   & (0.769)  & (0.359)  & (0.392)  \\
\hline
\end{tabular}
\label{tab:reaction-rates-top-172p9}
\end{table*}

\end{document}